\documentclass[aip,jcp,reprint,superscriptaddress,floatfix,raggedbottom]{revtex4-2}
\usepackage{etoolbox}
\usepackage[T1]{fontenc}
\usepackage{mathptmx}
\usepackage{microtype}
\usepackage{amsmath,amssymb}
\usepackage{graphicx}
\usepackage{booktabs}
\usepackage{silence}
\usepackage[hidelinks]{hyperref}
\usepackage{url}
\makeatletter
\patchcmd{\@bibdataout@aip}{aip41Control}{aip41Control,author="48"}{}{\PackageError{main}{Unable to update the AIP bibliography control entry}{}}
\makeatother
\graphicspath{{Figures/}}
\newsavebox{\panelbox}
\newcommand{\taggedpanel}[3][0.49]{%
  \begingroup
  \sbox{\panelbox}{\includegraphics[width=#1\linewidth]{#3}}%
  \usebox{\panelbox}%
  \makebox[0pt][l]{\hspace{-\wd\panelbox}\raisebox{\dimexpr\ht\panelbox-1.2em\relax}[0pt][0pt]{\hspace{0.35em}\textbf{(#2)}}}%
  \endgroup
}
\begin{document}

\title{Persistent Water-Starved Hydronium States Accompany Slow Grotthuss Hopping in HCl/NaCl Water--Ethanol Electrolytes}

\author{Vishwajit Rajesh}
\affiliation{\mbox{Department of Chemical Engineering, National Institute of Technology Tiruchirappalli, Tamil Nadu--620015, India}}
\author{Shiladitya Sengupta}
\affiliation{Department of Physics, Indian Institute of Technology Roorkee, \mbox{Uttarakhand--247667, India}}

\author{Nandlal Pingua}
\email{nandlal@nitt.edu}

\affiliation{\mbox{Department of Chemical Engineering, National Institute of Technology Tiruchirappalli, Tamil Nadu--620015, India}}

\begin{abstract}
The Grotthuss mechanism transports excess protons by reorganizing hydrogen-bond networks, but its response to local solvation changes and ion association in water--ethanol electrolytes remains incompletely resolved. We simulate water--ethanol cells with $[\mathrm{HCl}]=[\mathrm{NaCl}]\approx0.79$--0.92~M using molecular dynamics with an equivariant MACE potential fine-tuned to revPBE-D3 data over three active-learning rounds. Validation includes held-out structures, 84 density-functional-theory (DFT) single points from the model's own trajectories, 34 targeted DFT single points of water-starved hydronium environments, and 99 DFT points along frozen water-to-ethanol transfer coordinates. Across $x_{\mathrm{EtOH}}=0$--0.7301, sampled with 45 trajectories (eight one-proton cells and one four-proton cell per composition), the mean water-to-water hopping rate falls from $1.64\pm0.05$ to $0.59\pm0.22$~ps$^{-1}$ per proton (four-proton cells: 1.45 to 0.54~ps$^{-1}$), about 2.8-fold; because the high-ethanol cells are bimodal, the finite-sample slowdown plausibly spans 1.7- to 8-fold. The fraction of time in host--chloride contact rises from $0.05\pm0.01$ to $0.62\pm0.12$, and the hydronium first shell exchanges water (3.2 to 0.7 neighbors) for ethanol (0 to 1.6). At $x_{\mathrm{EtOH}}=0.7301$, all four mobile cells retain about one or more first-shell waters, whereas the nearly trapped cells remain persistently water-starved, averaging at most 0.4; chloride contact alone does not separate them. Because a water-to-water hop requires a nearby water acceptor, the low-water end of this relation is partly definitional, and the data do not establish whether contact causes water loss. Ethanol hosts the proton only transiently ($0.12\pm0.05$ of the time at the highest ethanol content). Frozen transfer scans show lower ethanol-side energies nearer transfer but provide no free-energy barrier.
\end{abstract}

\maketitle

\section{Introduction}

An excess proton in liquid water is not adequately described as a permanently localized hydronium ion. Its excess charge moves as hydrogen bonds break and form, producing structural diffusion through interconversion among hydrated configurations commonly described using Eigen-like and Zundel-like limiting structures. The presolvation picture emphasizes that a favorable local solvent arrangement precedes transfer: proton motion is coupled to collective solvent reorganization, not only to the instantaneous donor--acceptor distance.\citep{Agmon1995,Marx1999}

Water--ethanol mixtures are a natural setting to analyze how proton transport changes when the local supply of water is diluted. Diffraction and simulation studies report composition-dependent restructuring of the water hydrogen-bond network in these mixtures \citep{Gereben2017, Pothoczki2021} and in a companion study of water--ethanol--NaCl mixtures, we found that the largest water cluster fragments between $x_{\mathrm{EtOH}}=0.3511$ and 0.5197.\citep{Rajesh2026network} Here we add HCl and follow the excess proton directly, through its local solvation and host dynamics.

Proton transfer in aqueous alcohol mixtures has also been examined with ab initio molecular dynamics, including methanol--water systems.\citep{Morrone2006} More recently, machine-learned-potential simulations have quantified Grotthuss transfer and its contribution to transport in aqueous KOH;\citep{Lagerweij2025, Gullbrekken2026} these studies focus on temperature-dependent or concentration-dependent transport in a base electrolyte, rather than solvent-composition effects and proton-host association in an alcohol-containing acid/salt mixture. Experimentally, conductance has been measured for HCl and other electrolytes in ethanol--water mixtures, while X-ray absorption measurements in aqueous HCl identify hydronium--chloride contact pairs with a Zundel-like local structure.\citep{Spivey1967, Fulton2010} These macroscopic transport and structural measurements motivate two microscopic questions: does ethanol become a long-lived proton host, and how do local water depletion and chloride association contribute to changes in structural diffusion?

Sampling the coupled solvent and proton rearrangements over several compositions is demanding for direct ab initio molecular dynamics. Equivariant machine-learned interatomic potentials can extend sampling at a fixed electronic-structure reference, but their usefulness for reactive systems depends on validation in the local environments that control the chemistry. MACE is an equivariant message-passing architecture for atomistic energies and forces.\citep{Batatia2022,Batatia2025} In this work, we fine-tune a MACE potential to revPBE-D3 data and assess it using held-out structures, proton-state-resolved errors, on-policy DFT calculations, and explicit water-to-ethanol transfer scans.

The present study examines proton dynamics through four complementary analyses: a proton-focused MACE model validated on held-out and on-policy DFT data; a composition series with eight independent one-proton trajectories per composition and a larger four-proton control at every composition; hopping rates resolved by host--chloride contact state and related, trajectory by trajectory, to water remaining in the hydronium first shell; and transfer-path calculations comparing frozen-solvent water-to-ethanol scans at different times before transfer. The contribution is not the first simulation of proton transfer in aqueous alcohols or the first MLIP study of Grotthuss transport. Rather, to our knowledge, it is the combination of a water--ethanol composition series, explicit HCl/NaCl ion association, and proton-state-resolved validation and transfer-path checks. Our central questions are whether persistent water-starved states accompany slower hopping, whether chloride contact distinguishes slow from mobile cells, and whether ethanol acts as a persistent proton sink or a transient relay.

\section{Methods}

\subsection{Systems and compositions}

The simulated solvent is water and ethanol, with Na$^+$, Cl$^-$, and one or more excess protons. The one-proton cells contain one Na$^+$, two Cl$^-$, and one H$_3$O$^+$, giving a neutral cell and concentrations of $[\mathrm{HCl}]=[\mathrm{NaCl}]\approx0.79$--0.92~M and total $[\mathrm{Cl}^-]\approx1.6$--1.85~M. One-proton cells contain 166--205 atoms. Reference configurations span solvent ethanol mole fractions $x_{\mathrm{EtOH}}=0$, 0.1191, 0.2129, 0.3511, 0.4479, 0.5197, 0.6187, and 0.7301. The 0.1191 and 0.6187 compositions are held out of model fitting and represented in the test set. Production trajectories are analyzed at 0, 0.2129, 0.4479, 0.6187, and 0.7301. All cells were built with Packmol\citep{Martinez2009} at a fixed density for each composition, taken from NPT simulations of the corresponding proton-free NaCl water--ethanol mixtures with TIP4P/2005 water\citep{Abascal2005} and OPLS-AA ethanol\citep{Jorgensen1996} (as in Ref.~\onlinecite{Rajesh2026network}), with periodic boundary conditions and a 2.0~\AA{} minimum distance between atoms of different molecules; independent cells use different Packmol seeds, and any packing with a Cl--Cl distance below 3.5~\AA{} was rejected and repacked.

Larger, repacked cells contain four H$_3$O$^+$, four Na$^+$, and eight Cl$^-$ at each of the five production compositions. These four-proton cells contain 664--820 atoms. The volume is four times that of the one-proton cell (not a fourfold increase in each box dimension); the molecules are repacked rather than copied as a tiled one-proton cell. Each four-proton composition is a single trajectory and provides a size and proton-number comparison rather than an independent ensemble. One-proton and four-proton cells are denoted 1$\times$ and 4$\times$ in the figures. Production sampling comprises eight independently packed one-proton cells and one four-proton cell per composition: 45 trajectories and 2.25~ns of production in total. Representative proton-coordinate traces for water-to-water transfer in pure water and water-to-ethanol transfer in the ethanol-rich mixture are provided in the supplementary material.

\subsection{Reference electronic structure and MACE training}

Reference energies and forces were calculated with Quantum ESPRESSO using revPBE exchange--correlation and the zero-damping D3 dispersion correction.\citep{Giannozzi2009, Zhang1998, Grimme2010} Scalar-relativistic optimized norm-conserving Vanderbilt pseudopotentials (PseudoDojo v0.4, PBE, standard accuracy) were used for all elements.\citep{Hamann2013,vanSetten2018} Plane-wave cutoffs were 80~Ry for wavefunctions and 320~Ry for the charge density; calculations used the $\Gamma$ point and an electronic self-consistency threshold of $10^{-9}$~Ry. The cutoff was checked for convergence on the H$_3$O$^+$ cell.

The MACE potential (version 0.3.15) was fine-tuned from a proton-free water/ethanol/NaCl model derived from MACE-MP-0.\citep{Batatia2022, Batatia2025} Training used the starting model's atomic energy references, energy and force loss weights of 1 and 100, a learning rate of $3\times10^{-4}$, batch size 4, 100 epochs, and float32 arithmetic. The first active-learning round contributed 720 MD frames. Proton-centered diagnostics motivated a second round of 109 frames targeting ethanol-protonated and hydronium--chloride contact configurations. A third round added 254 DFT-labelled frames focused on ethanol-protonated states, HCl-like geometries, and Cl--Cl separations of 2.6--3.4~\AA{}. The 23 pathological Cl--Cl collapse frames from round two (Cl--Cl approximately 1.9~\AA{}) were excluded from v3 (720 + 109 + 254 $-$ 23 = 1060 frames), and the training parser excluded frames with a minimum Cl--Cl separation below 2.5~\AA{}. Thus, v3 improves accuracy for sampled noncollapsed close Cl--Cl configurations; it is not validated for the excluded collapse geometry. The final v3 data set contains 811 training, 91 validation, and 158 test frames. The test split holds out compositions and targeted trajectories rather than randomly splitting adjacent frames from the same trajectory.

\subsection{Potential validation}

We report energy and force root-mean-square errors (RMSEs) on the held-out test set and force errors resolved by proton state. For the on-policy check, 84 structures sampled from v3 production trajectories were relabelled with DFT. A second, targeted set of 34 structures was taken from the $x_{\mathrm{EtOH}}=0.7301$ trajectories and selected by the water content of the hydronium first shell: hydronium with no first-shell water, with and without chloride contact, chloride-paired hydronium retaining a water neighbor, and ordinary hydronium references from the same trajectories. State-energy errors are calculated relative to H$_3$O$^+$ structures from the same trajectory; this pairing reduces cell-specific energy offsets but is not a free-energy or equilibrium-population estimate. Transfer-path validation comprises 99 DFT points from nine frozen environments: three water-to-ethanol events, one per composition from one-proton cells 1, 3, and 1 at $x_{\mathrm{EtOH}}=0.2129$, 0.4479, and 0.7301 (NVE window, 40.6--45.0~ps) respectively, each sampled at three configurations before transfer with 11 positions of the transferring proton. Energies are compared relative to the minimum of each individual scan. We also assess NVE energy drift and the short-range H--H contacts sampled by production trajectories relative to the training configurations.

\subsection{Molecular dynamics}

Molecular dynamics was performed with the Atomic Simulation Environment.\citep{Larsen2017} Initial structures were minimized with the v3 potential at fixed cell using BFGS (maximum force 0.10~eV\,\AA{}$^{-1}$, up to 500 steps), heated from 100 to 298.15~K over 5~ps, and equilibrated for 15~ps.

The production interval spans 20--70~ps: 20--40~ps in NVT Langevin dynamics at 298.15~K with friction 0.002~fs$^{-1}$ (2~ps$^{-1}$), followed by 40--70~ps of NVE dynamics initialized from the 40~ps restart. The time step is 0.5~fs, and unwrapped coordinates are saved every 20~fs. In the NVE segment, each cell retains the total energy of its 40~ps configuration, so the mean temperatures of individual one-proton cells span 272--315~K (mean 295~K); four-proton cells span 288--306~K. This spread is expected for cells of this size: an NVE trajectory started from a canonical configuration has a mean-temperature standard deviation of roughly $T/\sqrt{3N}$ (for a heat capacity of about $3k_\mathrm{B}$ per atom), about 13~K for the one-proton and 6~K for the four-proton cells.

Langevin and NVE windows are pooled for the reported 20--70~ps production statistics; their comparison suggests Langevin rates may be 10--20\% lower in the one-proton cells, while the composition trend persists in each window. All MD runs used float32 arithmetic.

\subsection{Proton-host and structural analysis}

Each excess proton is assigned to its nearest oxygen. A water oxygen is a proton host when it has three attached hydrogens; an ethanol oxygen is a host when it has at least two. Proton tracks are linked between frames by minimizing the summed displacement of oxygen positions. A host change is counted as a hop only when the new host persists for at least 0.1~ps; the supplementary material reports a persistence-threshold sensitivity analysis. A water-to-water hop is a change between successive water hosts, including changes separated by a transient ethanol host. In 2.7--7.8\% of accepted water-to-water hops, the donor--acceptor O--O distance at the hop frame exceeds 2.7~\AA{}, indicating relay through an intermediate host held for less than 0.1~ps.

For a shared-proton pair, $\delta=d(\mathrm{O-H})-d(\mathrm{O'-H})$. Structures with $|\delta|<0.1$~\AA{} are classified as Zundel-like and those with $|\delta|>0.3$~\AA{} as Eigen-like. A host--chloride contact is defined by the host oxygen lying within 3.3~\AA{} of Cl$^-$. First-shell coordination uses a 3.0~\AA{} oxygen--oxygen cutoff from the hydronium oxygen. Radial distribution functions (RDFs), coordination numbers, host fractions, contact fractions, and host-episode survival curves are computed from the saved trajectories.

To separate contributions from contact and non-contact configurations, each water-to-water hop is assigned the contact state of the host the proton leaves (the last frame before the hop). State-resolved rates are the number of hops from a state divided by the proton time spent in that state, pooled across the one-proton cells at each composition; their uncertainty is estimated by bootstrap resampling of cells. For each trajectory we also record the mean number of water and ethanol oxygens within 3.0~\AA{} of the hydronium oxygen. Uncertainties of one-proton composition means are SEMs across independent cells. Four-proton uncertainties are SEMs across five non-overlapping 10-ps blocks of the single trajectory; where contact episodes exceed 10~ps ($x_{\mathrm{EtOH}}\geq0.62$) neighboring blocks are correlated and these SEMs are lower bounds.

\section{Results}

\subsection{Validation in proton-centered environments}

\begin{figure*}[!t]
\centering
\taggedpanel[0.49]{a}{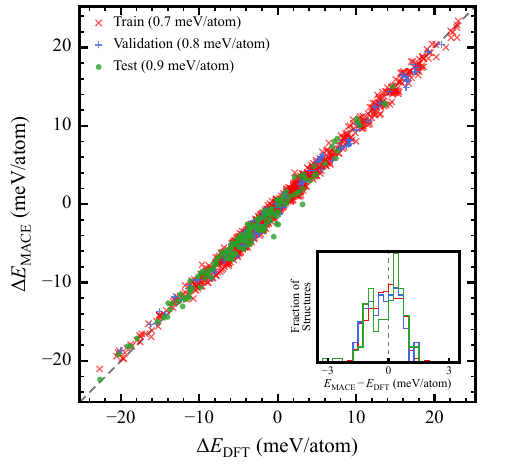}\hfill\taggedpanel[0.49]{b}{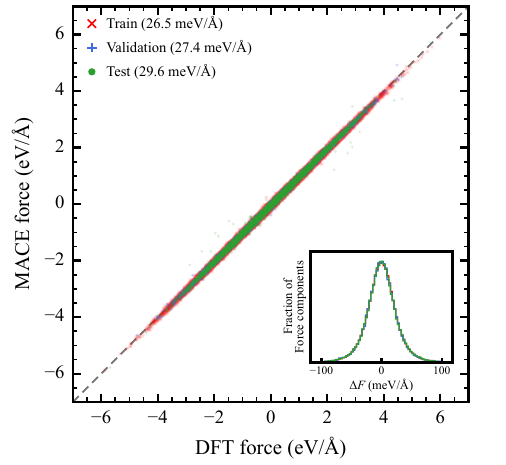}
\caption{Held-out parity for the v3 MACE potential. (a) Energy parity; (b) force parity.}
\label{fig:validation-parity}
\end{figure*}

The v3 held-out test errors are 0.88~meV\,atom$^{-1}$ for energy and 29.6~meV\,\AA{}$^{-1}$ for forces, compared with 1.50~meV\,atom$^{-1}$ and 57.0~meV\,\AA{}$^{-1}$ for v2 on the same test frames [Fig.~\ref{fig:validation-parity}]. For the added noncollapsed Cl--Cl test geometries at 2.6--3.4~\AA{}, the force RMSE is 32.6~meV\,\AA{}$^{-1}$. The v3 test set does not validate the excluded Cl--Cl collapse configurations below 2.5~\AA{}.

\begin{figure*}[!t]
\centering
\taggedpanel[0.49]{a}{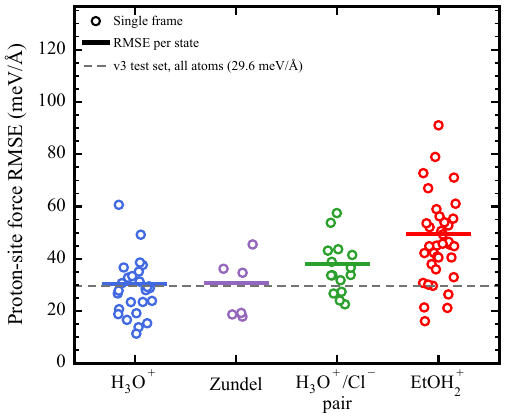}\hfill\taggedpanel[0.49]{b}{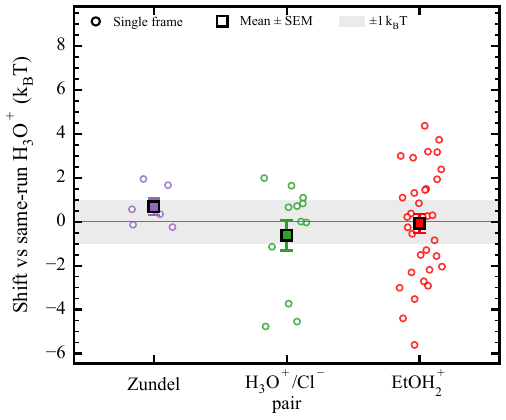}
\caption{Proton-state validation. (a) Proton-site force RMSE by state on 84 on-policy DFT structures; (b) state-energy shifts relative to same-trajectory H$_3$O$^+$ structures, with bootstrap SEM error bars in $k_\mathrm{B}T$. Numbers of structures per state, and of those with a same-trajectory reference, are listed in the supplementary material.}
\label{fig:validation-states}
\end{figure*}

For 84 on-policy DFT configurations from production, the all-atom energy RMSE is 0.93~meV\,atom$^{-1}$ and the force RMSE is 25.9~meV\,\AA{}$^{-1}$ (0.88 times the test-set force RMSE). Proton-site force RMSEs are 30.4~meV\,\AA{}$^{-1}$ for H$_3$O$^+$, 30.6~meV\,\AA{}$^{-1}$ for Zundel-like structures, 37.9~meV\,\AA{}$^{-1}$ for host--chloride contacts, and 49.6~meV\,\AA{}$^{-1}$ for ethanol-protonated structures [Fig.~\ref{fig:validation-states}(a)]. The ethanol-host value is the largest among these tested states and limits detailed transfer-dynamics accuracy.

\begin{figure*}[!t]
\centering
\taggedpanel[0.49]{a}{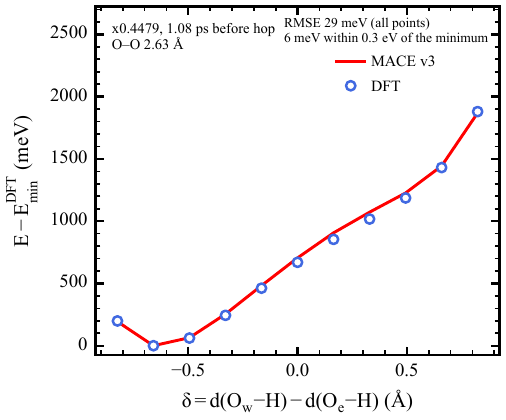}\hfill
\taggedpanel[0.49]{b}{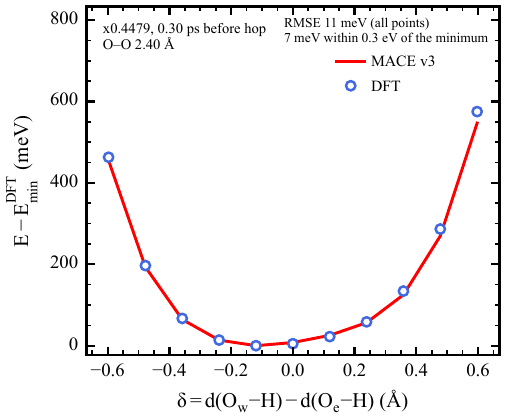}\\[2pt]
\taggedpanel[0.49]{c}{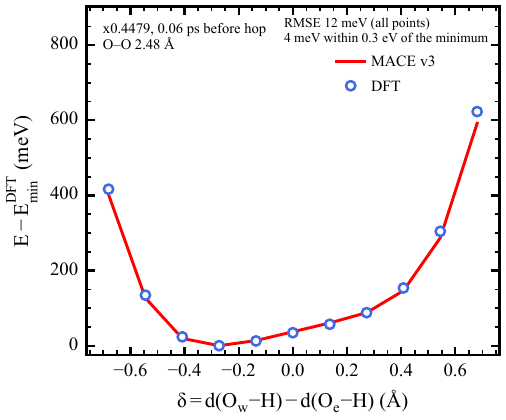}\hfill
\taggedpanel[0.49]{d}{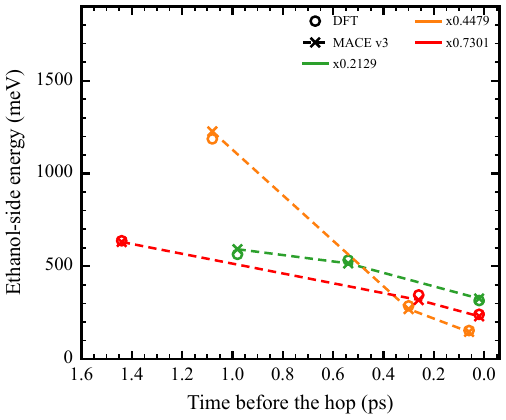}
\caption{DFT and MACE transfer-path energies. (a)--(c) Frozen-environment water-to-ethanol scans at $x_{\mathrm{EtOH}}=0.4479$, ordered by time before transfer: 1.08, 0.30, and 0.06~ps (sampling labels long, short, and mid); the corresponding donor--acceptor O--O distances are 2.63, 2.40, and 2.48~\AA{}. (d) Ethanol-side energy relative to the scan minimum along three transfer events. The ethanol-side energy decreases with decreasing time before transfer, whereas the O--O distance does not decrease monotonically. These scans are not free-energy barriers.}
\label{fig:transfer-validation}
\end{figure*}

Relative to H$_3$O$^+$ frames from the same trajectories, the mean energy shifts are $+0.69\pm0.40\,k_\mathrm{B}T$ for Zundel-like structures, $-0.61\pm0.58\,k_\mathrm{B}T$ for contact pairs, and $-0.07\pm0.44\,k_\mathrm{B}T$ for ethanol-protonated structures [Fig.~\ref{fig:validation-states}(b)]. These bootstrap uncertainties reflect the sampled trajectory groups; the shifts test relative model energies, not true proton-state free energies. Across the nine frozen transfer scans, the DFT--MACE profile RMSE is 18.4~meV overall and 7.0~meV within 0.3~eV of each scan minimum; DFT and MACE locate the same minimum in eight of nine scans [Fig.~\ref{fig:transfer-validation}(a)--(c)]. On the 34 targeted structures, in which the hydronium has no first-shell water (21 structures) or one (13), the force RMSE is 26.3~meV\,\AA{}$^{-1}$ and the energy RMSE 0.82~meV\,atom$^{-1}$; relative to hydronium frames of the same trajectory, the water-starved states are shifted by $+0.1\pm1.0\,k_\mathrm{B}T$ (no chloride contact) and $+1.9\pm1.2\,k_\mathrm{B}T$ (chloride contact), neither significant. Within this precision, the model does not over-stabilize the water-starved environments that accompany slow hopping. Evaluating the same model in float64 instead of the float32 used for all MD changes forces by 0.008~meV\,\AA{}$^{-1}$ RMS (at most 0.07~meV\,\AA{}$^{-1}$) on the 276 test and on-policy structures, more than three orders of magnitude below the force error. Total energies shift by 0.04--0.21~meV\,atom$^{-1}$, but this offset is nearly constant within a trajectory (same-trajectory energy differences change by at most $0.22\,k_\mathrm{B}T$). No float64 MD comparison was performed; these single-point checks indicate that precision effects on the sampled configurations and same-trajectory state shifts are small. NVE whole-run linear fits give energy drifts below 0.001~meV\,atom$^{-1}$\,ps$^{-1}$ across all 45 production runs. Short intermolecular H--H contacts are less frequent in production than in the DFT training data at every separation; the shortest production contacts (1.41--1.44~\AA{}) lie close to the shortest training contacts (1.44--1.56~\AA{}) and occur in at most 1.7\% of frames of any run. Global parity, proton-state checks, and transfer-path validation are shown separately in Figs.~\ref{fig:validation-parity}--\ref{fig:transfer-validation}.

\subsection{Local structure and water solvation}

At $x_{\mathrm{EtOH}}=0$, simulated RDF peaks are broadly consistent with reported structural benchmarks. The water--water oxygen peak is at 2.77--2.83~\AA{}, close to the approximately 2.8~\AA{} ambient-water value.\citep{Skinner2013} The hydronium--water oxygen peak is at 2.50--2.53~\AA{} in the one-proton and four-proton cells, consistent with the 2.5~\AA{} hydronium--water O--O distance from ab initio MD.\citep{Tuckerman1995} The Cl--H peak is 2.23~\AA{}; isotope-substitution neutron diffraction reports a Cl--D nearest-neighbor distance in the 2.2--2.3~\AA{} range, so the comparison is approximate rather than isotope-identical.\citep{Powell1988} The Cl--O$_\mathrm{w}$ peak is 3.18--3.19~\AA{}, close to the 3.14~\AA{} EXAFS value.\citep{Fulton2010} The hydronium--chloride RDF has a local contact peak at 2.92~\AA{} in the pooled one-proton cells and 3.03~\AA{} in the four-proton cell; in the one-proton data the more prominent peak near 3.8~\AA{} reflects the rarity of contact at $x_{\mathrm{EtOH}}=0$. The contact peak is consistent with the 2.98~\AA{} Cl--O separation reported for aqueous HCl contact pairs.\citep{Fulton2010} The Na--O$_\mathrm{w}$ peak is 2.46--2.48~\AA{}, longer than the 2.38~\AA{} reference value for aqueous Na$^+$ hydration.\citep{Galib2017} The one-proton and four-proton cells give similar RDF peak positions at $x_{\mathrm{EtOH}}=0$.

The water-oxygen coordination profiles depend on the species considered. Across $x_{\mathrm{EtOH}}=0$, 0.2129, 0.4479, 0.6187, and 0.7301, the mean coordination numbers decrease from 5.7 to 1.9 around Na$^+$ (3.2~\AA{} cutoff), 7.5 to 1.6 around Cl$^-$ (3.9~\AA{}), 3.22 to 0.79 around the hydronium host (3.0~\AA{}; RDF-integrated coordination number), and 4.1 to 1.0 around neutral water (3.3~\AA{}). The intermediate values show that chloride and hydronium lose water neighbors most strongly, whereas Na$^+$ coordination approaches a plateau at high ethanol content (2.0 and 1.9 at 0.6187 and 0.7301). A frame-by-frame count of oxygens within 3.0~\AA{} of the tracked hydronium oxygen gives first-shell water counts of 3.20 to 0.66, rounded to 3.2 to 0.7 elsewhere in the text. In the same count, the mean ethanol-oxygen number rises from 0 through 0.6, 1.0, and 1.3 to 1.6. Thus, the proton-bearing shell becomes ethanol-enriched rather than simply emptying as water is lost.

\begin{figure*}[!t]
\centering
\taggedpanel[0.49]{a}{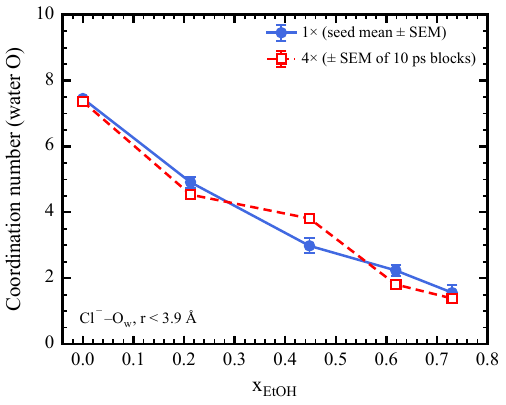}\hfill\taggedpanel[0.49]{b}{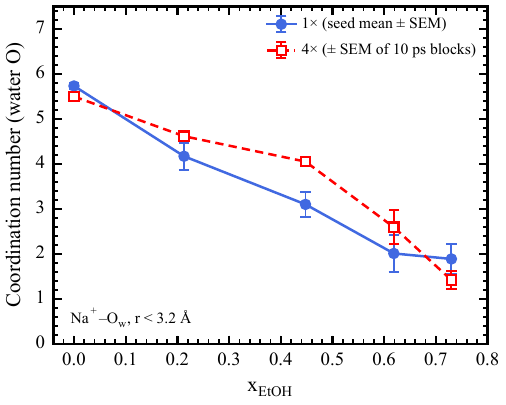}
\caption{Water-oxygen coordination as ethanol content increases. (a) Around chloride; (b) around sodium. 1$\times$ values are means $\pm$ SEM across eight independent one-proton cells per composition; 4$\times$ values are from one box per composition, with error bars showing SEM across five non-overlapping 10-ps blocks.}
\label{fig:structure-ions}
\end{figure*}

RDFs are provided in the supplementary material. Figs.~\ref{fig:structure-hydronium} and \ref{fig:structure-ions} summarize the composition-dependent coordination and hydronium-shell trends.

\begin{figure*}[!t]
\centering
\taggedpanel[0.49]{a}{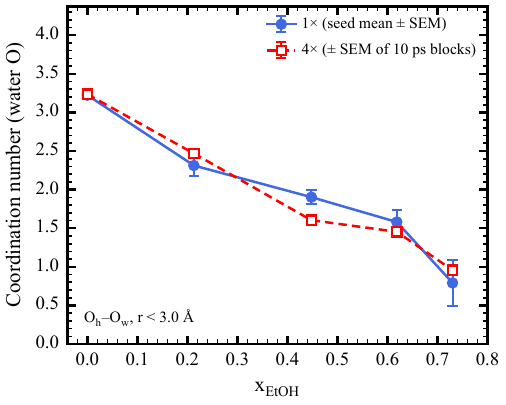}\hfill\taggedpanel[0.49]{b}{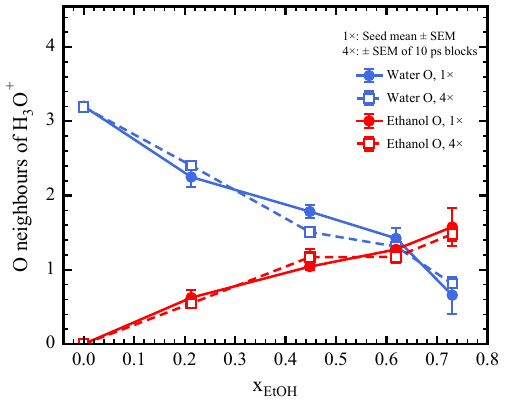}
\caption{Hydronium solvation versus ethanol fraction. (a) Water-oxygen coordination around the hydronium host; (b) water and ethanol oxygen neighbors in its first shell. In both panels, 1$\times$ values are means $\pm$ SEM across eight independent one-proton cells per composition; 4$\times$ values are from one box per composition, with error bars showing SEM across five non-overlapping 10-ps blocks.}
\label{fig:structure-hydronium}
\end{figure*}

\subsection{Water-to-water hopping slows with ethanol content}
\label{sec:hopping}

The mean one-proton water-to-water hopping rate decreases overall from $1.64\pm0.05$~ps$^{-1}$ per proton at $x_{\mathrm{EtOH}}=0$ to $0.59\pm0.22$~ps$^{-1}$ at 0.7301. The point estimates correspond to about a 2.8-fold decrease, but the high-ethanol cells are bimodal: four of eight make almost no net water-to-water hops in 50~ps (0.00--0.06~ps$^{-1}$), while the other four hop at 1.00--1.34~ps$^{-1}$. The composition mean is therefore set by the fraction of trapped cells. Treating that fraction as binomial (four of eight; 95\% interval 0.16--0.84) and combining it with the mean rates of the mobile and trapped cells gives an $x_{\mathrm{EtOH}}=0.7301$ rate of about 0.2--1.0~ps$^{-1}$, that is, a slowdown of roughly 1.7-fold to 8-fold rather than a precise threefold effect (supplementary material). Intermediate estimates are $1.28\pm0.07$, $1.21\pm0.08$, and $0.98\pm0.08$~ps$^{-1}$ at $x_{\mathrm{EtOH}}=0.2129$, 0.4479, and 0.6187, respectively: the rate changes little between 0.2129 and 0.4479 and declines at higher ethanol content, although the sparse composition sampling does not locate the onset of the decline. The four-proton cells give 1.45, 1.16, 1.20, 1.08, and 0.54~ps$^{-1}$ at the five compositions and are single-run comparisons, not an independent ensemble. At the moment of transfer, donor--acceptor O--O distance distributions are similar for water-to-water and ethanol-involving hops (supplementary material), but these hop-conditioned geometries are a consistency check and do not establish that ethanol leaves transfer geometry unchanged.

\begin{figure*}[!t]
\centering
\taggedpanel[0.49]{a}{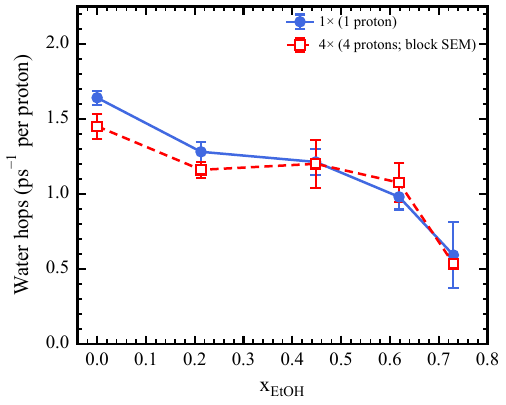}\hfill
\taggedpanel[0.49]{b}{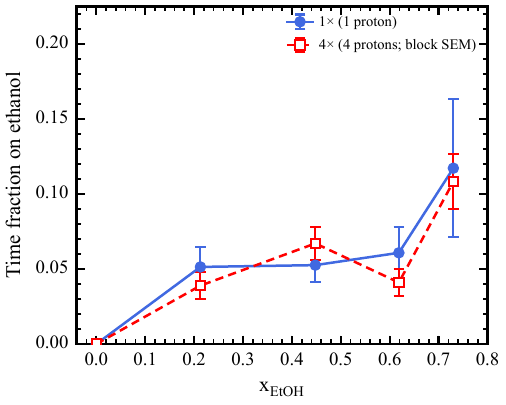}\\[2pt]
\taggedpanel[0.49]{c}{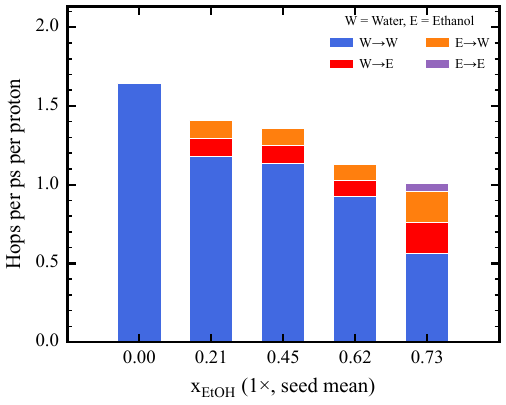}\hfill
\taggedpanel[0.49]{d}{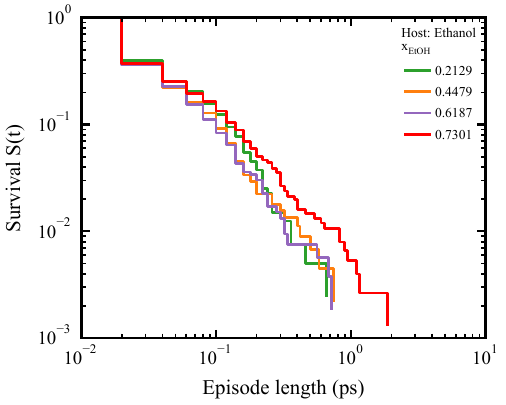}
\caption{Proton-host dynamics over the 20--70~ps production interval. (a) Net water-to-water hops per proton; (b) fraction of time assigned to an ethanol host; (c) hop-type rates; (d) survival of ethanol-host episodes, pooled over the one-proton cells at each composition. In (a) and (b), 1$\times$ values are means $\pm$ SEM across eight independent one-proton cells per composition; 4$\times$ values are from one box per composition, with error bars showing SEM across five non-overlapping 10-ps blocks. Panel (c) shows 1$\times$ hop-type rates averaged over the eight cells at each composition (stacked bars, no error bars); its water-to-water component counts direct water-to-water host changes only, whereas panel (a) also counts water-to-water hops relayed through a transient ethanol host.}
\label{fig:hopping-rates}
\end{figure*}

At $x_{\mathrm{EtOH}}=0.7301$, nearly half of host changes involve an ethanol oxygen. Water-to-ethanol and ethanol-to-water transitions occur at 0.20~ps$^{-1}$ each, ethanol-to-ethanol transitions at 0.05~ps$^{-1}$, and water-to-water transitions at 0.56~ps$^{-1}$. The mean ethanol-host fraction is $0.12\pm0.05$ in the one-proton cells and 0.108 in the four-proton cell. The seed-to-seed uncertainty means the ethanol fraction should not be read as a strict upper bound. The balanced transfer rates and short host occupancy are consistent with ethanol acting as a transient relay rather than a long-lived sink. Ethanol-host episodes are short at every composition: 0.3--1.3\% last longer than 0.5~ps and none longer than about 2~ps, with only a modestly longer tail at $x_{\mathrm{EtOH}}=0.7301$ [Fig.~\ref{fig:hopping-rates}(d)]. The Zundel-like fraction decreases from $0.137\pm0.003$ to $0.097\pm0.014$ in the one-proton cells (four-proton cells: 0.123 to 0.082) across the same composition range.

The NVE-to-Langevin ratio of summed water-hop rates is 1.13 (68\% bootstrap interval 1.05--1.23) for the 24 one-proton cells with $x_{\mathrm{EtOH}}\leq0.45$ and 1.16 (1.07--1.26) across all 40 one-proton cells. These comparisons suggest that Langevin rates may be about 10--20\% lower than NVE rates in the one-proton cells, although the five four-proton cells give a ratio of 0.87, with NVE slower than Langevin. The composition trend is the same in either one-proton window: 1.62 to 0.54~ps$^{-1}$ (Langevin) and 1.66 to 0.63~ps$^{-1}$ (NVE). We retain pooled rates as finite-time estimates but do not rule out a modest thermostat effect on their magnitude. Running-rate and persistence-threshold diagnostics are provided in the supplementary material.

\begin{figure*}[!t]
\centering
\taggedpanel[0.49]{a}{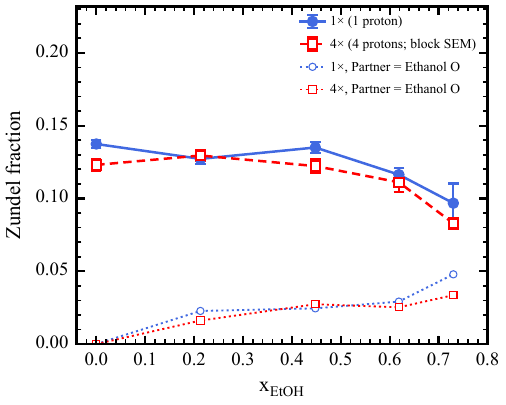}\hfill\taggedpanel[0.49]{b}{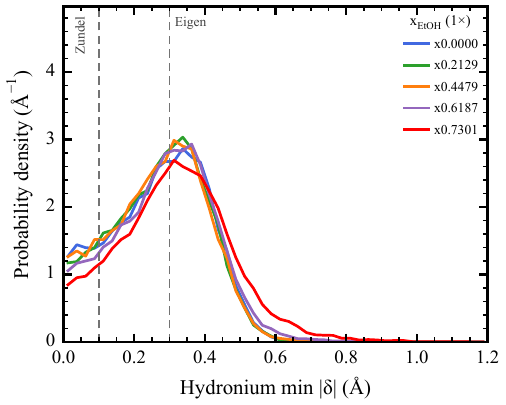}
\caption{Proton-sharing structure over the 20--70~ps production interval. (a) Zundel-like fraction, with 1$\times$ means $\pm$ SEM across eight independent one-proton cells per composition and 4$\times$ values from one box per composition with SEM across five non-overlapping 10-ps blocks. (b) Hydronium $|\delta|$ distributions for the 1$\times$ cells.}
\label{fig:hopping-structure}
\end{figure*}

The rate, ethanol-host occupancy, and hop-type trends are shown in Fig.~\ref{fig:hopping-rates}; proton-sharing metrics are shown in Fig.~\ref{fig:hopping-structure}.

\subsection{Host--chloride contacts become more persistent}

Across the five production compositions, the mean host--chloride contact fraction rises from $0.05\pm0.01$ through $0.18\pm0.05$, $0.19\pm0.06$, and $0.27\pm0.09$ to $0.62\pm0.12$. The corresponding four-proton single-run fractions are 0.05, 0.09, 0.20, 0.35, and 0.44. Contact episodes lengthen with ethanol content: the longest episode lasts 1.5~ps in water and 25 and 43~ps at $x_{\mathrm{EtOH}}=0.6187$ and 0.7301. At 0.7301, three of eight one-proton cells are in contact for more than 90\% of the 50~ps production window. These long episodes are finite-time observations rather than equilibrium lifetimes; at the highest ethanol fractions, some approach the duration of the trajectory and are right-censored.

Short O--H$\cdots$Cl geometries are rare in production. Distances below 1.4~\AA{} occur in at most 0.24\% of frames in any run, rather than defining the typical host--chloride contact. The prevalent state is a water-hosted proton near chloride, consistent with the hydronium--chloride contact motif seen by EXAFS in aqueous HCl.\citep{Fulton2010}

\begin{figure*}[!t]
\centering
\taggedpanel[0.49]{a}{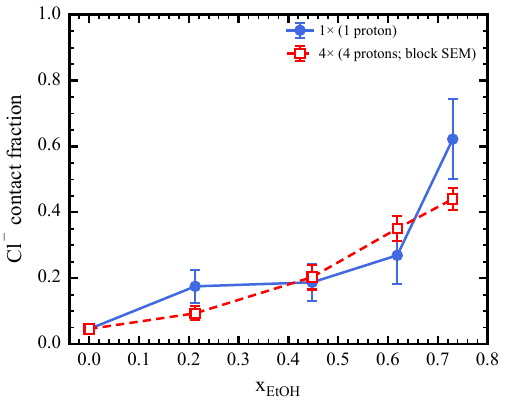}\hfill\taggedpanel[0.49]{b}{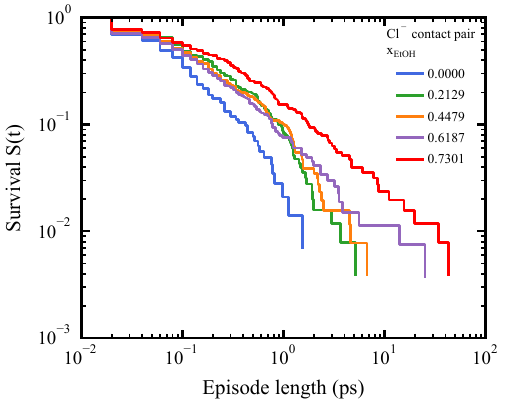}
\caption{Host--chloride association. (a) Host--chloride contact fraction, with 1$\times$ means $\pm$ SEM across eight independent one-proton cells per composition and 4$\times$ values from one box per composition with error bars showing SEM across five non-overlapping 10-ps blocks. (b) 1$\times$ contact-episode survival curves, with episodes pooled across all eight one-proton cells at each composition.}
\label{fig:pairing-lifetimes}
\end{figure*}

\begin{figure*}[!t]
\centering
\taggedpanel[0.49]{a}{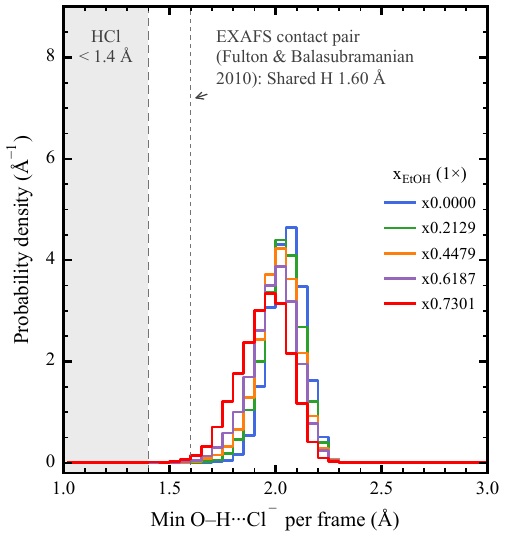}\hfill\taggedpanel[0.49]{b}{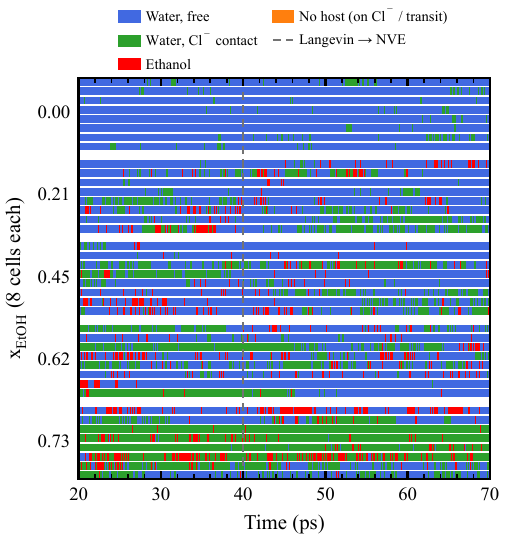}
\caption{Host--chloride geometries and proton-host states. (a) Shortest O--H$\cdots$Cl distance distribution; (b) host state versus time for each 1$\times$ run (blue, free water host; green, water host in contact with chloride; red, ethanol host; orange, no assigned host). Each strip is one independent one-proton cell; rows are grouped by composition, with cells 1--8 ordered top to bottom within each group. The dashed vertical line marks the Langevin-to-NVE switch at 40~ps.}
\label{fig:pairing-structure}
\end{figure*}

Contact occupancy and episode survival are presented in Fig.~\ref{fig:pairing-lifetimes}; the contact-distance distribution and time-resolved host assignments are shown in Fig.~\ref{fig:pairing-structure}.

\subsection{Persistent water-starved states accompany slow hopping}

Resolving the hopping rate by contact state shows when chloride association correlates with hopping. Pooled over the one-proton cells, the water-to-water rate from non-contact (free) hosts is 1.64, 1.29, 1.24, 1.01, and 0.84~ps$^{-1}$ at the five compositions, and from hosts in chloride contact is 1.75, 1.26, 1.08, 0.89, and 0.44~ps$^{-1}$. Up to $x_{\mathrm{EtOH}}=0.6187$, the two rates are similar within their bootstrap uncertainties, so association with chloride does not by itself slow hopping there. At 0.7301, the one-proton contact rate is numerically lower than the free rate (0.44$\pm$0.21 versus 0.84$\pm$0.33~ps$^{-1}$), but the uncertainties overlap; the four-proton single-run rates are 0.35 and 0.68~ps$^{-1}$. The free rate also decreases across the series, so the overall slowdown is not explained by chloride association alone.

\begin{figure*}[!t]
\centering
\taggedpanel[0.49]{a}{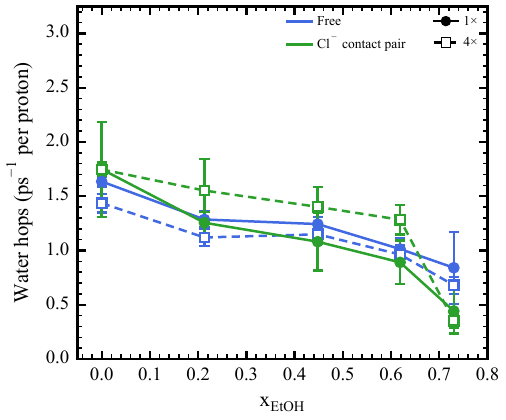}\hfill\taggedpanel[0.49]{b}{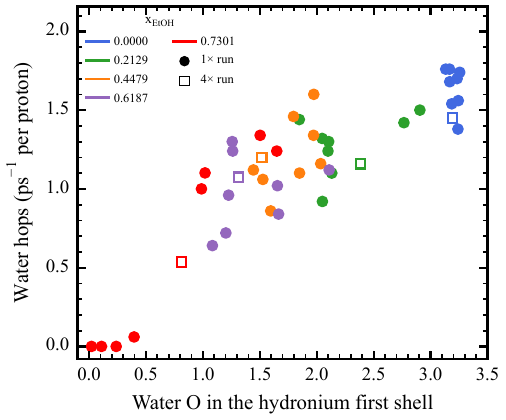}
\caption{Contact-state-resolved hopping and first-shell water. (a) Water-to-water hopping rate from free hosts and hosts in chloride contact, pooled over cells at each composition (1$\times$ error bars: bootstrap over cells; 4$\times$ uncertainty: Poisson estimates from hop counts). (b) Water-to-water hopping rate of every trajectory versus the mean number of water oxygens within 3.0~\AA{} of the hydronium oxygen (filled circles, one-proton cells; open squares, four-proton cells; colors, composition). The low-water end is partly constrained by the water-to-water hop definition; the within-composition comparison at $x_{\mathrm{EtOH}}=0.7301$ is the more informative contrast.}
\label{fig:water-shell}
\end{figure*}

At the level of individual trajectories, the relation between water coordination and hopping is most informative within the eight cells at $x_{\mathrm{EtOH}}=0.7301$: all four mobile cells (1.00--1.34~ps$^{-1}$) retain around one or more first-shell waters, whereas the four nearly trapped cells (0.00--0.06~ps$^{-1}$) average 0.02--0.4. This within-composition split is stronger evidence than pooling all 45 trajectories, because first-shell water also varies systematically with composition, and because a water-to-water hop is impossible without a nearby water acceptor. Contact fraction alone does not separate the eight cells: three slow cells remain in chloride contact for 83--98\% of the time, but a mobile cell also remains in contact for 95\% while retaining about one water and hopping at 1.10~ps$^{-1}$. The fourth slow cell is rarely in contact (8\%) and instead shuttles between one water host and ethanol, spending 31\% of the time on ethanol. The four-proton cell at $x_{\mathrm{EtOH}}=0.7301$ shows the same split when its protons are analyzed separately: two protons with 0.01 and 0.19 first-shell waters make no water-to-water hops, whereas two with 1.3 and 1.7 waters hop at 1.1 and 1.0~ps$^{-1}$, respectively; all 16 protons of the other four-proton cells retain at least 0.9 waters and hop at 0.7--1.6~ps$^{-1}$ (supplementary material). These observations support persistent water-starved states as a correlate of slow hopping, not a causal sequence. Event-aligned averages show no systematic order either: across 216 contact onsets at $x_{\mathrm{EtOH}}\geq0.62$ the mean first-shell water is 1.25 before and 1.21 after onset, and across 79 water-starvation onsets the contact fraction is 0.65 before and 0.63 after, so contact formation does not remove first-shell water on picosecond timescales, and starvation mostly develops in protons that are already paired. The apparent near-zero rate below about 0.5 first-shell waters is partly definitional and should not be interpreted as an independently established threshold (Fig.~\ref{fig:water-shell}).

\subsection{Frozen transfer scans near ethanol acceptance}

The nine scans sample three water-to-ethanol events at three configurations each, with the surrounding solvent frozen. In the earliest configurations, 0.98--1.44~ps before the event, the ethanol-side energy is 0.56--1.19~eV above the scan minimum. The sampling labels are not chronological for the $x_{\mathrm{EtOH}}=0.4479$ event: the configuration labelled short is 0.30~ps before transfer (O--O distance 2.40~\AA{}; ethanol-side energy 0.29~eV), while the one labelled mid is 0.06~ps before transfer (2.48~\AA{}; 0.15~eV). Ordered by time before transfer, the ethanol-side energy decreases in all three events (0.56, 0.53, 0.32~eV at $x_{\mathrm{EtOH}}=0.2129$; 1.19, 0.29, 0.15~eV at 0.4479; 0.64, 0.35, 0.24~eV at 0.7301), whereas the O--O distance does not contract monotonically (2.63, 2.40, 2.48~\AA{} at 0.4479). DFT and MACE agree reasonably on the profiles (18.4~meV RMSE overall and 7.0~meV within 0.3~eV of the scan minima), but the moving-proton scan-force RMSE is 116~meV\,\AA{}$^{-1}$ (63~meV\,\AA{}$^{-1}$ on the proton site). These scans do not establish a free-energy barrier or transfer kinetics.

These three sampled events are consistent with ethanol-side configurations becoming energetically more accessible in frozen environments nearer transfer, but they do not establish that solvent reorganization gates the rate. The solvent is frozen along each scan, and the configurations do not measure the free-energy cost of solvent rearrangement or first-shell refilling; a collective free-energy surface would require enhanced sampling along appropriate solvent coordinates.

Representative transfer-path energy profiles are shown in Fig.~\ref{fig:transfer-validation}; the supplementary material provides the full set of energy and force scans.

\subsection{Chloride association and first-shell water}

Host--chloride contact becomes more frequent, and episodes lengthen with ethanol content. Up to $x_{\mathrm{EtOH}}=0.6187$, contact and free hosts have similar water-to-water rates within uncertainty; at 0.7301 the one-proton contact rate is numerically lower, but its uncertainty overlaps the free-host estimate, while the four-proton result is a single correlated-proton trajectory. Three of the four nearly trapped cells are in contact, but the mobile cell that is in contact 95\% of the time shows that contact alone is insufficient. Event-aligned averages around contact and starvation onsets show no systematic change in either quantity, so the present trajectories do not establish whether chloride association displaces water or whether water-starved states are more likely to enter contact; most starvation onsets occur in protons that are already in contact. Ethanol enrichment and chloride contact are therefore observed correlates of local water depletion, not demonstrated causes. This interpretation is consistent with the presolvation picture, in which transfer involves a suitably solvated acceptor.\citep{Agmon1995,Marx1999}

The comparison with experimental conductivity should remain qualitative. Conductance measurements on HCl in ethanol--water mixtures report macroscopic transport by all charged species, whereas the rate calculated here counts changes in a proton-host assignment in concentrated HCl/NaCl cells.\citep{Spivey1967} A proton-host hopping rate is not interchangeable with ionic conductivity or a measured proton diffusion coefficient.

\subsection{Model scope and limitations}

The proton-specific validation is stronger than a global test RMSE alone: it includes on-policy forces, relative state-energy comparisons with same-trajectory references, a targeted check of water-starved environments, and DFT scans along transfer coordinates. The model does not over-stabilize the sampled water-starved states within the precision of these tests, but the validation does not establish the free-energy barriers for leaving or refilling those states. The ethanol-protonated state has the largest tested proton-site force error, and transfer timing through ethanol remains the least certain part of the model. The excluded Cl--Cl collapse frames are outside the validated domain; only noncollapsed Cl--Cl approaches in the sampled 2.6--3.4~\AA{} range are tested.

The nuclei are classical, so nuclear quantum effects such as zero-point motion and tunneling are absent. The electronic-structure reference is revPBE-D3; other functionals could alter proton affinities and ion-pair energetics. The study samples one electrolyte concentration, with a total chloride concentration of about 1.6--1.85~M in small boxes roughly 12~\AA{} across; contact statistics are specific to this concentration and box size. The one-proton cells do not include proton--proton interactions, while the four-proton cells are single runs with four correlated protons. There are eight independent one-proton cells and one four-proton cell per composition, with 50~ps of production per run. At $x_{\mathrm{EtOH}}\geq0.62$, contact episodes reach 25--43~ps and are right-censored by the 50~ps trajectories, so contact fractions are not fully converged. The 0.1~ps host-persistence rule defines accepted hops; water-to-water hops can include brief ethanol intermediates, and Langevin friction of 2~ps$^{-1}$ may lower rates by roughly 10--20\% in the initial production window. All MACE simulations are at fixed volume, with densities from classical NPT simulations of the proton-free mixtures rather than re-equilibrated with the MACE potential. In NVE, each small cell retains its initial energy and samples a slightly different temperature (272--315~K, consistent with canonical energy fluctuations at this size), which adds per-cell scatter to the NVE rates; composition means are averaged over this spread (mean 295~K). Longer trajectories (which would capture the onsets of the long contact and starvation episodes that are already under way at the start of the present runs), more four-proton replicas, and nuclear-quantum and functional-sensitivity tests are needed to sharpen the mechanistic conclusions.

\section{Conclusion}

In this work, we investigated how excess-proton transport responds to the dilution of water by ethanol and to chloride association in concentrated HCl/NaCl water--ethanol electrolytes. We combined a MACE potential fine-tuned to revPBE-D3 data and validated in proton-centered environments with molecular dynamics across five compositions, and related hopping rates, trajectory by trajectory, to chloride contact and to the water remaining in the hydronium first shell. This proton-focused MACE potential predicts lower mean water-to-water hopping at high ethanol content: the one-proton point estimate decreases from 1.64 to 0.59~ps$^{-1}$ between pure water and $x_{\mathrm{EtOH}}=0.7301$ (four-proton single runs: 1.45 to 0.54~ps$^{-1}$). At $x_{\mathrm{EtOH}}=0.7301$, four one-proton cells are nearly trapped, and four remain mobile, so the mean corresponds to about a 2.8-fold decrease, but the finite-sample slowdown plausibly ranges from about 1.7-fold to 8-fold. The strongest trajectory-level result is within this composition: the mobile cells retain about one or more first-shell waters, while the nearly trapped cells are persistently water-starved. Because water-to-water hopping requires a water acceptor, the association between low first-shell water and low hopping rate is partly definitional; the contact-state comparison further shows that chloride contact alone is insufficient and does not establish whether contact causes water loss. Ethanol hosts the proton transiently and participates in balanced transfer events, though transfer timing is the least certain part of the model. Frozen DFT transfer scans show lower ethanol-side energies in configurations closer in time to transfer but do not provide a free-energy barrier. The conclusions are limited by finite sampling, high ionic strength and small boxes, one concentration, classical nuclei, and the revPBE-D3 reference. Natural extensions of this work include enhanced-sampling free-energy calculations for entering and leaving water-starved states, path-integral simulations to include nuclear quantum effects, and longer, larger simulations over a range of acid and salt concentrations that would converge the contact statistics and allow comparison with measured conductivities. Applying the same validated workflow to other alcohols and cosolvents would test whether water starvation of the proton host is a general feature of slowed Grotthuss transport in mixed solvents.

\section*{Supplementary Material}
\vspace{-0.4cm}
See the supplementary material for electronic-structure and training details; additional DFT validation and precision checks; transfer scans and RDFs; production observables and uncertainties; thermostat, persistence, contact-state, per-proton, and onset analyses; and stability and energy-conservation checks.

\vspace{-0.2cm}
\begin{acknowledgments}
\vspace{-0.4cm}
We acknowledge the National Supercomputing Mission (NSM) for providing computing resources of `PARAM Porul' at NIT Trichy, which is implemented by C-DAC and supported by the Ministry of Electronics and Information Technology (MeitY) and the Department of Science and Technology (DST), Government of India.
\end{acknowledgments}

\vspace{-0.2cm}
\section*{Author Declarations}
\vspace{-0.4cm}
\subsection*{Conflict of Interest}
\vspace{-0.4cm}
The authors have no conflicts to disclose.

\vspace{-0.4cm}
\subsection*{Author Contributions}
\vspace{-0.4cm}
\textbf{Vishwajit Rajesh}: Conceptualization (equal); Methodology; Software; Investigation (equal); Formal analysis; Data curation; Validation; Visualization; Writing -- original draft.

\vspace{0.20 cm}

\textbf{Shiladitya Sengupta}: Conceptualization (equal); Investigation (equal); Writing -- review \& editing (equal).

\vspace{0.20 cm}

\textbf{Nandlal Pingua}: Conceptualization (equal); Investigation (equal); Writing -- review \& editing (equal).

\renewcommand{\refname}{REFERENCES}
\bibliography{refs}
\end{document}


\title{Supplementary Material for: Persistent Water-Starved Hydronium States Accompany Slow Grotthuss Hopping in HCl/NaCl Water--Ethanol Electrolytes}

\author{Vishwajit Rajesh}
\affiliation{Department of Chemical Engineering, National Institute of Technology Tiruchirappalli, \mbox{Tamil Nadu--620015, India}}
\author{Shiladitya Sengupta}
\affiliation{Department of Physics, Indian Institute of Technology Roorkee, \mbox{Uttarakhand--247667, India}}
\author{Nandlal Pingua}
\email{nandlal@nitt.edu}
\affiliation{Department of Chemical Engineering, National Institute of Technology Tiruchirappalli, \mbox{Tamil Nadu--620015, India}}
\keeptitleonpage
\maketitle
\vspace{-1 cm}
\tableofcontents

\section{Systems, electronic structure, and potential training}

Reference configurations span solvent ethanol mole fractions $\xe=0$, 0.1191, 0.2129, 0.3511, 0.4479, 0.5197, 0.6187, and 0.7301. The 0.1191 and 0.6187 compositions are held out of model fitting and represented in the test set, together with additional targeted trajectories. Production statistics use $\xe=0$, 0.2129, 0.4479, 0.6187, and 0.7301. The one-proton cells contain one Na$^+$, two Cl$^-$, and one $\HthreeO$ in a neutral box and have 166--205 atoms. The larger four-proton cells contain four Na$^+$, eight Cl$^-$, and four $\HthreeO$, have 664--820 atoms, and were independently repacked rather than created by tiling a small cell. All cells were packed with Packmol [L.\ Mart\'{\i}nez, R.\ Andrade, E.\ G.\ Birgin, and J.\ M.\ Mart\'{\i}nez, J.\ Comput.\ Chem.\ \textbf{30}, 2157 (2009)] at a fixed density per composition, taken from NPT simulations of the corresponding proton-free NaCl water--ethanol mixtures with TIP4P/2005 water [J.\ L.\ F.\ Abascal and C.\ Vega, J.\ Chem.\ Phys.\ \textbf{123}, 234505 (2005)] and OPLS-AA ethanol [W.\ L.\ Jorgensen, D.\ S.\ Maxwell, and J.\ Tirado-Rives, J.\ Am.\ Chem.\ Soc.\ \textbf{118}, 11225 (1996)], as described in [V.\ Rajesh, S.\ Sengupta, and N.\ Pingua, arXiv:2611.39592 (2026)]. Packing used periodic boundaries, a 2.0~\AA{} intermolecular tolerance, and a separate seed for each independent cell; any packing with a Cl--Cl distance below 3.5~\AA{} was rejected and repacked. Each composition corresponds to $[\mathrm{HCl}]=[\mathrm{NaCl}]\approx0.79$--0.92~M and total $[\mathrm{Cl}^-]\approx1.6$--1.85~M. Production sampling comprises eight independently packed one-proton cells and one four-proton cell at each of the five compositions, for 45 trajectories with 50~ps of production each.

\begin{table}[!htp]
\centering
\tablesize
\caption{Reference electronic-structure settings and MACE fine-tuning parameters. Pseudopotentials: D.\ R.\ Hamann, Phys.\ Rev.\ B \textbf{88}, 085117 (2013); M.\ J.\ van Setten \emph{et al.}, Comput.\ Phys.\ Commun.\ \textbf{226}, 39 (2018).}
\label{tab:si-settings}
\begin{tabular}{@{}ll@{}}
\toprule
Quantity & Setting \\
\midrule
\multicolumn{2}{@{}l}{\emph{Electronic structure}} \\
\quad DFT code & Quantum ESPRESSO \\
\quad Exchange--correlation & revPBE + D3, zero damping \\
\quad Wavefunction / charge-density cutoff & 80 / 320~Ry \\
\quad Pseudopotentials & ONCV, PseudoDojo v0.4 (PBE, scalar-relativistic, standard) \\
\quad Brillouin-zone sampling & $\Gamma$ point \\
\quad Electronic convergence threshold & $10^{-9}$~Ry \\
\addlinespace
\multicolumn{2}{@{}l}{\emph{MACE fine-tuning}} \\
\quad MACE version & 0.3.15 \\
\quad Starting potential & Proton-free water/ethanol/NaCl model from MACE-MP-0 \\
\quad Energy / force loss weights & 1 / 100 \\
\quad Learning rate; batch size; epochs & $3\times10^{-4}$; 4; 100 \\
\quad Training precision & float32 \\
\bottomrule
\end{tabular}
\end{table}

The first active-learning round supplied 720 labelled MD frames. Proton-centered diagnostics motivated a second round of 109 targeted frames for ethanol-protonated configurations and hydronium--chloride contacts. The final v3 training set also added 254 DFT-labelled frames, including HCl-like geometries and noncollapsed Cl--Cl separations from 2.6 to 3.4~\AA{}. The 23 pathological collapse frames from round two, with Cl--Cl distances near 1.9~\AA{} and approximately $-15$ to $-17$~meV/atom energy errors, were excluded; frames with a minimum Cl--Cl distance below 2.5~\AA{} were filtered from v3 (Table~\ref{tab:si-split}: $720+109+254-23=1060$ frames). Consequently, v3 is evaluated for sampled noncollapsed short contacts, not for the excluded collapse geometry.

\begin{table}[!htp]
\centering
\tablesize
\caption{Final v3 data-set partition and its origin. Whole compositions and targeted trajectories were held out to reduce leakage from adjacent MD frames.}
\label{tab:si-split}
\begin{tabular}{@{}lS[table-format=-3.0]@{}}
\toprule
Partition & {Frames} \\
\midrule
Training & 811 \\
Validation & 91 \\
Test & 158 \\
\addlinespace
Round 1 (MD sampling) & 720 \\
Round 2 (targeted) & 109 \\
Round 3 (v3 additions) & 254 \\
Excluded Cl--Cl collapse frames (round 2) & -23 \\
\bottomrule
\end{tabular}
\end{table}

\section{Held-out and on-policy potential validation}

On the same 158 held-out test frames, the v3 energy RMSE is 0.88~meV/atom and the force RMSE is 29.6~meV/\AA{}, compared with 1.50~meV/atom and 57.0~meV/\AA{} for v2. The v3 test set includes whole held-out compositions and targeted trajectories, rather than a random frame split. The short-range Cl--Cl test group covers 2.6--3.4~\AA{}; it gives a force RMSE of 32.6~meV/\AA{}. These values do not validate Cl--Cl distances below 2.5~\AA{}, which were deliberately excluded.

\begin{table}[!htp]
\centering
\tablesize
\caption{Test-set comparison on identical held-out v2/v3 frames and selected difficult test groups.}
\label{tab:si-test}
\begin{tabular}{@{}lS[table-format=3.2]S[table-format=2.2]@{}}
\toprule
Test group / metric & {v2} & {v3} \\
\midrule
All-frame energy RMSE (meV/atom) & 1.50 & 0.88 \\
All-frame force RMSE (meV/\AA{}) & 57.0 & 29.6 \\
Cl--Cl, 2.6--3.4~\AA{} force RMSE (meV/\AA{}) & 112.6 & 32.6 \\
Proton adjacent to Cl$^-$ force RMSE (meV/\AA{}) & 75.3 & 32.9 \\
Cl$^-$ force RMSE (meV/\AA{}) & 393 & 74 \\
\bottomrule
\end{tabular}
\end{table}

The on-policy evaluation labels 84 structures drawn from v3 production trajectories. Proton-site force errors are calculated over the local core rather than averaged over every atom in the cell. State-energy shifts are referenced to $\HthreeO$ frames from the same trajectory and bootstrapped within run; they are relative model-energy diagnostics, not free energies or population estimates.

\begin{table}[!htp]
\centering
\tablesize
\caption{On-policy v3 errors for 84 DFT-labelled production structures. $E$ is the energy RMSE; $F_{\mathrm{all}}$ is the all-atom force RMSE; $F_{\mathrm{core}}$ is evaluated on the proton-local region.}
\label{tab:si-onpolicy}
\begin{tabular}{@{}l
                S[table-format=2.0]
                S[table-format=1.2]
                S[table-format=2.1]
                S[table-format=2.1]
                S[table-format=+1.2(2)]@{}}
\toprule
State & {$n$} & \hd{$E$\\(meV/atom)} & \hd{$F_{\mathrm{all}}$\\(meV/\AA{})} & \hd{$F_{\mathrm{core}}$\\(meV/\AA{})} & \hd{Shift vs $\HthreeO$\\($\kT$)} \\
\midrule
$\HthreeO$ reference & 27 & 0.95 & 24.9 & 30.4 & \na \\
Zundel-like          &  6 & 0.94 & 23.5 & 30.6 & +0.69 \pm 0.40 \\
Host--Cl$^-$ contact & 15 & 0.94 & 26.0 & 37.9 & -0.61 \pm 0.58 \\
EtOH$_2^+$           & 36 & 0.90 & 27.0 & 49.6 & -0.07 \pm 0.44 \\
\midrule
All structures       & 84 & 0.93 & 25.9 & 40.9 & \na \\
\bottomrule
\end{tabular}
\end{table}

\begin{figure}[!htp]
\centering
\taggedpanel[0.32]{a}{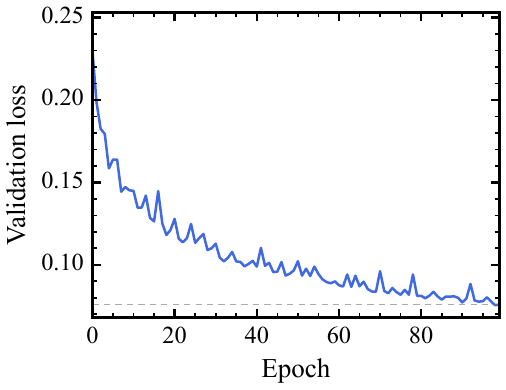}\hfill
\taggedpanel[0.32]{b}{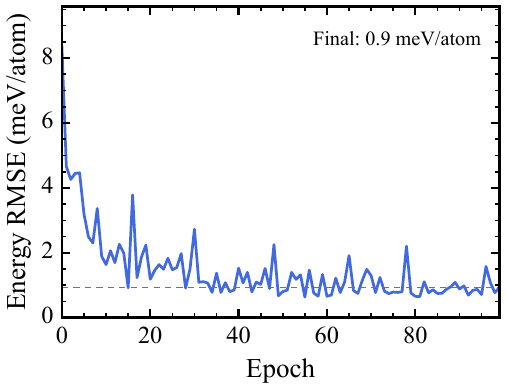}\hfill
\taggedpanel[0.32]{c}{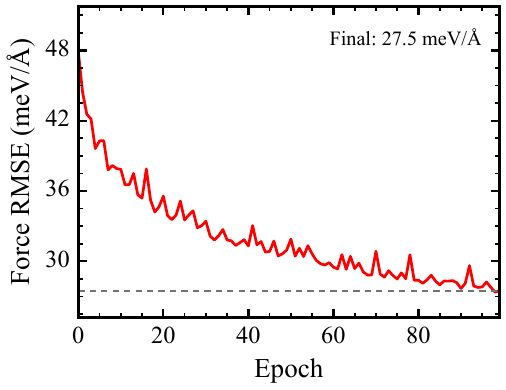}
\caption{v3 optimization and error diagnostics during training: (a) validation loss, (b) energy RMSE, and (c) force RMSE. The held-out test values are reported separately in Table~\ref{tab:si-test}.}
\label{fig:si-training}
\end{figure}

\begin{figure}[!htp]
\centering
\panel[0.52]{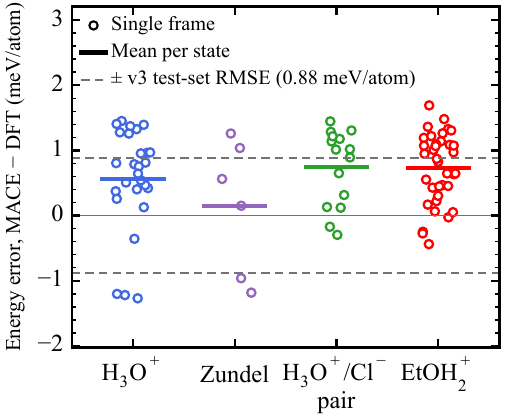}
\caption{On-policy energy errors resolved by proton state for 84 DFT-labelled structures from v3 production trajectories (counts per state in Table~\ref{tab:si-onpolicy}). State-energy shifts in Table~\ref{tab:si-onpolicy} use matched same-trajectory $\HthreeO$ references.}
\label{fig:si-onpolicy-energy}
\end{figure}

The state-specific shifts are available only for structures with a same-trajectory $\HthreeO$ reference (6 Zundel-like, 12 contact-pair, and 33 EtOH$_2^+$ structures contribute to those estimates). Frames without a matched reference still contribute to force errors. Figure~\ref{fig:si-training} summarizes training and held-out errors, while Fig.~\ref{fig:si-onpolicy-energy} shows the distribution of on-policy energy errors.

\begin{figure}[!htp]
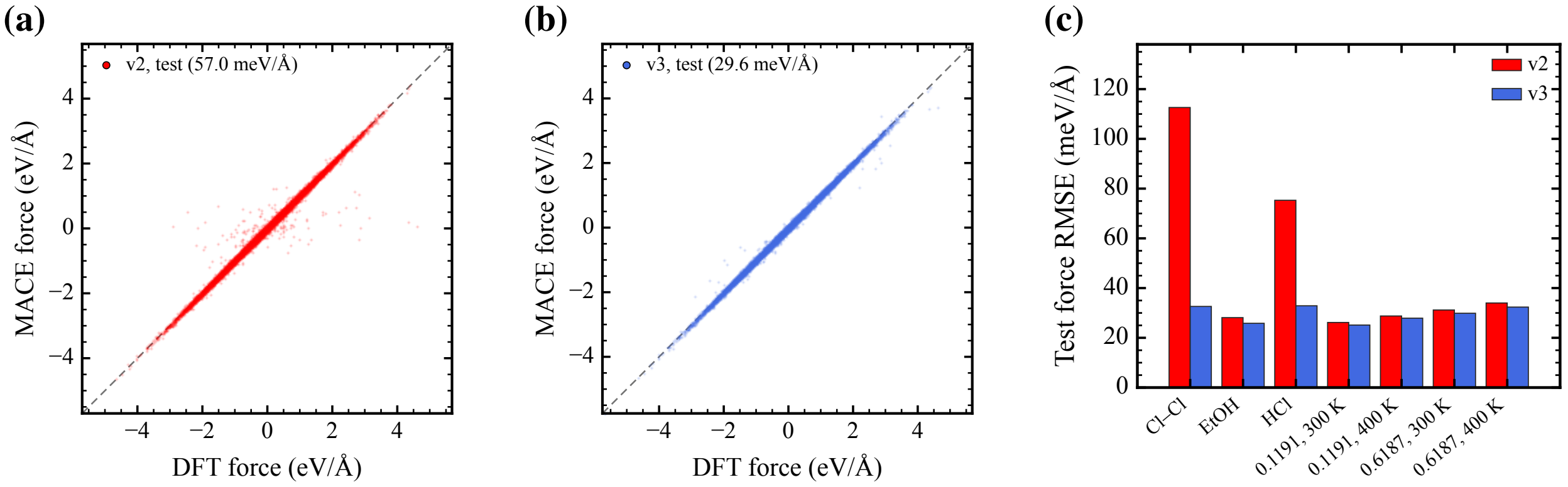

\centering
\taggedpanelh[0.288]{a}{FigS2a_parity_F_v2.pdf}\hfill
\taggedpanelh[0.288]{b}{FigS2b_parity_F_v3.pdf}\hfill
\taggedpanelh[0.288]{c}{FigS2c_rmse_by_group_F.pdf}
\caption{Force parity on the same test structures for (a) v2 and (b) v3, and (c) group-resolved force RMSE. The energy comparison is included in the accompanying figure files.}
\label{fig:si-v2-v3}
\end{figure}

\begin{figure}[!htp]
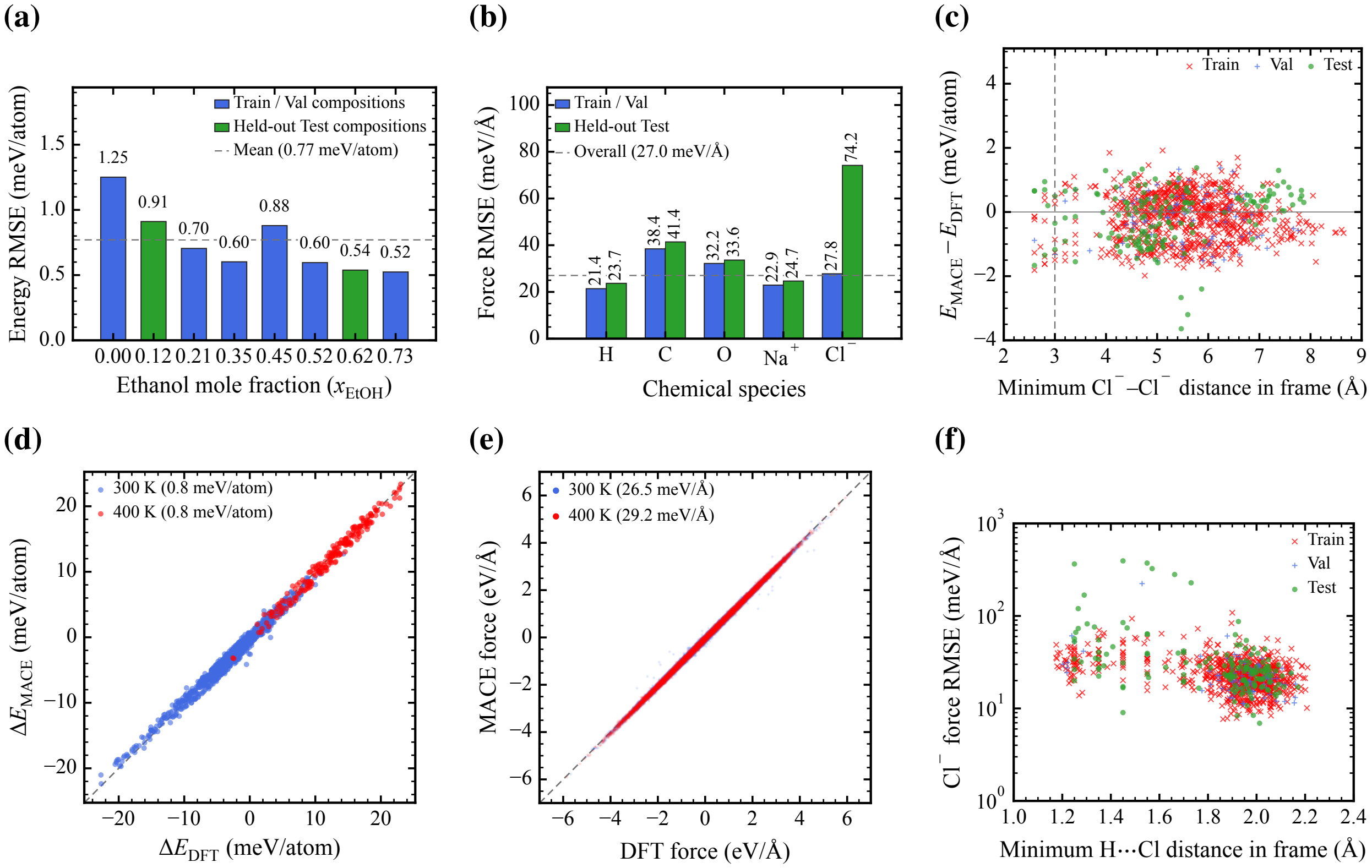

\centering
\taggedpanelrow[0.32]{a}{FigS3a_rmse_by_composition.pdf}{0.266}\hfill
\taggedpanelrow[0.32]{b}{FigS3b_force_rmse_by_species.pdf}{0.266}\hfill
\taggedpanelrow[0.32]{c}{FigS3c_energy_error_vs_clcl.pdf}{0.266}\rowgap
\taggedpanelrow[0.32]{d}{FigS3d_energy_parity_by_temperature.pdf}{0.295}\hfill
\taggedpanelrow[0.32]{e}{FigS3e_force_parity_by_temperature.pdf}{0.295}\hfill
\taggedpanelrow[0.32]{f}{FigS3f_cl_outliers.pdf}{0.295}
\caption{Additional v3 accuracy diagnostics: (a) RMSE by composition, (b) force RMSE by species, (c) energy error versus minimum Cl--Cl distance, (d) energy and (e) force parity by sampling temperature, and (f) Cl$^-$ force outliers versus the minimum H$\cdots$Cl distance.}
\label{fig:si-accuracy}
\end{figure}

\begin{figure}[!htp]
\centering
\taggedpanelh[0.365]{a}{FigS4a_training_makeup.pdf}\hspace{0.06\linewidth}%
\taggedpanelh[0.365]{b}{FigS4b_force_error_ccdf.pdf}
\caption{(a) DFT-labelled training data by composition and proton state. (b) Cumulative fraction of test-set atoms above a given force-error magnitude for v2 and v3; the largest per-atom error decreases from 5.7 to 1.1~eV/\AA{}.}
\label{fig:si-data-error}
\end{figure}

\begin{figure}[!htp]
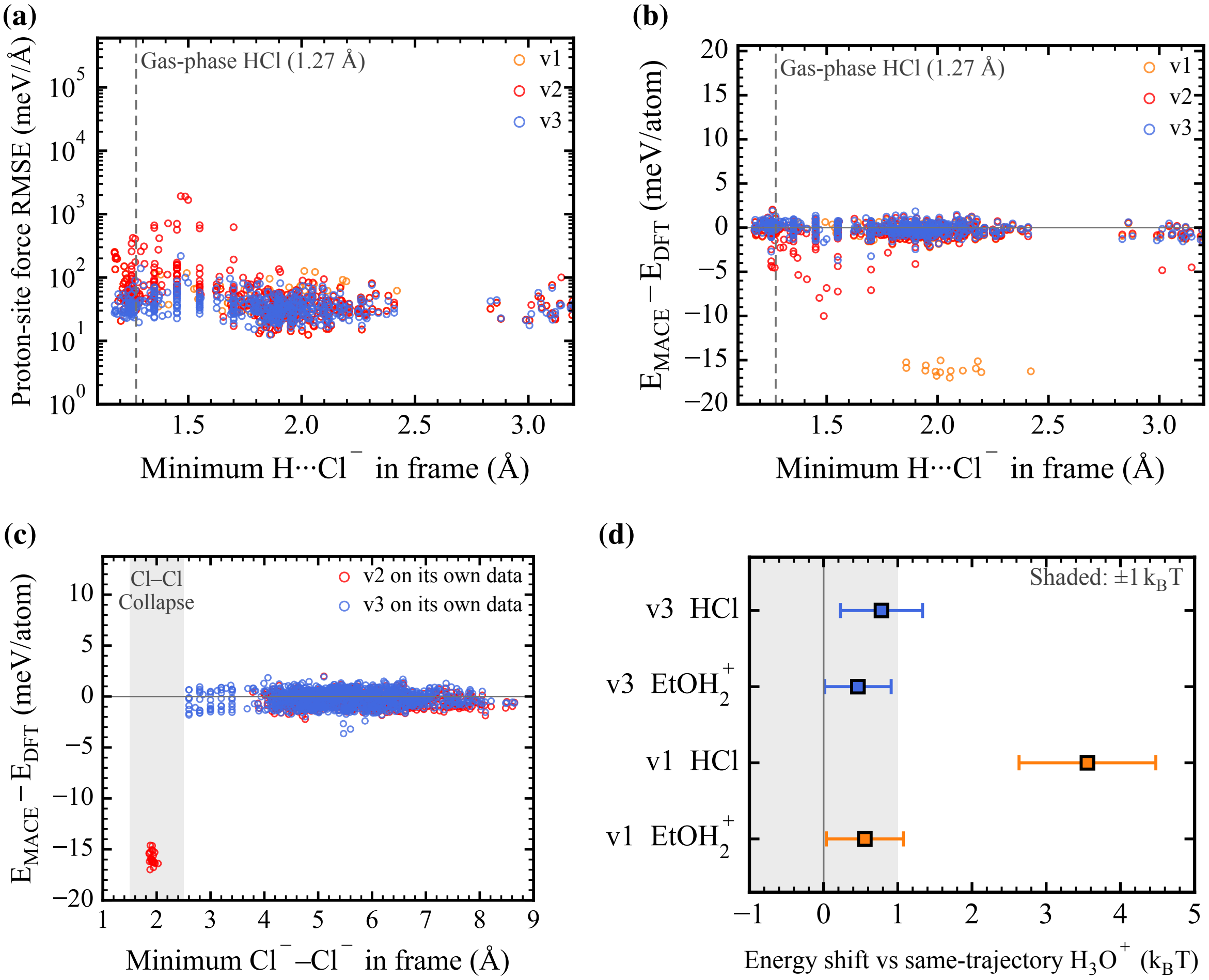

\centering
\taggedpanelh[0.361]{a}{FigS6a_failure_Fcore_vs_HCl.pdf}\hspace{0.04\linewidth}%
\taggedpanelh[0.361]{b}{FigS6b_failure_dE_vs_HCl.pdf}\rowgap
\taggedpanelh[0.339]{c}{FigS6c_failure_dE_vs_ClCl.pdf}\hspace{0.04\linewidth}%
\taggedpanelh[0.339]{d}{FigS6d_shift_v1_v3.pdf}
\caption{Diagnostics motivating the active-learning rounds: (a) proton-site force error and (b) energy error versus minimum H--Cl distance (dashed line: gas-phase HCl bond length, 1.27~\AA{}); (c) energy error versus minimum Cl--Cl distance; (d) same-trajectory relative energy shifts for selected proton states (Cl--Cl collapse cells excluded; shaded band, $\pm1\,\kT$). Collapse frames below 2.5~\AA{} were excluded from v3; their errors do not validate that geometry.}
\label{fig:si-rounds}
\end{figure}

\subsection{Targeted check of water-starved hydronium environments}

\begin{figure}[!htp]
\centering
\taggedpanel[0.32]{a}{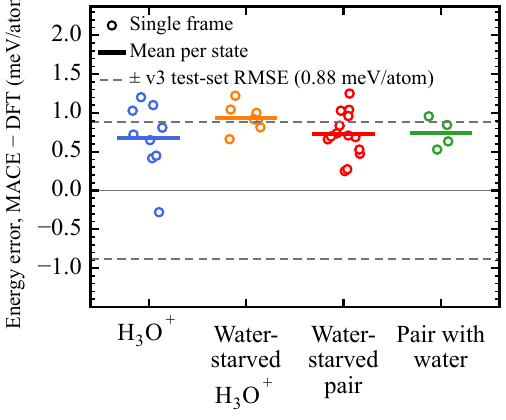}\hfill
\taggedpanel[0.32]{b}{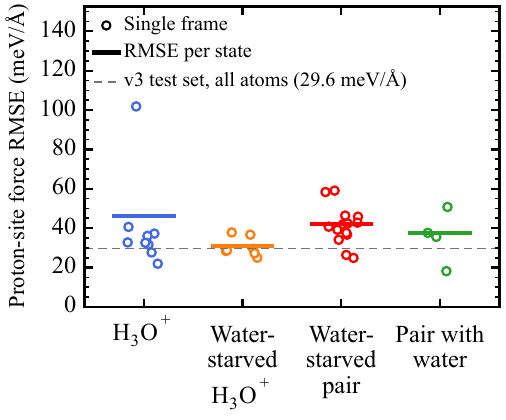}\hfill
\taggedpanel[0.32]{c}{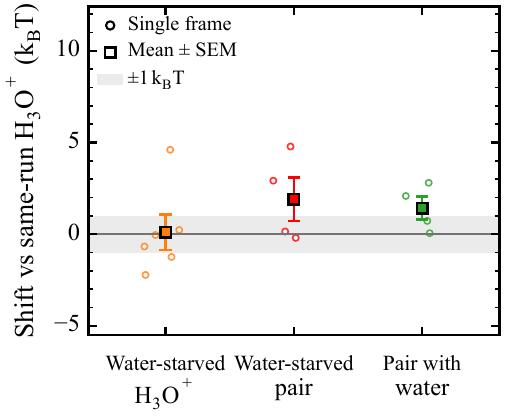}
\caption{Targeted DFT check of water-starved hydronium environments (34 structures, $\xe=0.7301$). (a) Energy error per structure, (b) proton-core force RMSE, and (c) energy shift relative to same-trajectory hydronium structures. Table~\ref{tab:si-starved} gives the number of structures in each state and, for (c), the number with a same-trajectory reference ($n_\mathrm{s}$).}
\label{fig:si-starved}
\end{figure}

The mechanistic interpretation in the main text rests on hydronium environments with no first-shell water. These were not selected specifically in the on-policy set above, so 34 further structures were drawn from five $\xe=0.7301$ one-proton trajectories (cells 1, 3, 4, 5, 6 of Table~\ref{tab:si-x073}) by the number of water oxygens within 3.0~\AA{} of the hydronium oxygen and the host--chloride contact state (3.3~\AA{}), and relabelled with the same DFT settings as the training data (Table~\ref{tab:si-starved}, Fig.~\ref{fig:si-starved}). Water-starved structures have no first-shell water (21 structures); the other 13 have exactly one. Cells 3 and 4 never contain a hydronium with a water neighbor and no chloride contact, so their structures have no same-trajectory reference and contribute to force and energy errors but not to the shifts. All 34 structures are classified as hydronium by the independent proton-state rule; none is HCl-like.

\begin{table}[!htp]
\centering
\tablesize
\caption{v3 errors on 34 targeted DFT structures from $\xe=0.7301$ trajectories. Shifts are relative to hydronium structures of the same trajectory; $n_\mathrm{s}$ is the number of structures with such a reference.}
\label{tab:si-starved}
\begin{tabular}{@{}l
                S[table-format=2.0]
                S[table-format=1.2]
                S[table-format=2.1]
                S[table-format=2.1]
                S[table-format=1.0]
                S[table-format=+1.2(3)]@{}}
\toprule
State & {$n$} & \hd{$E$\\(meV/atom)} & \hd{$F_{\mathrm{all}}$\\(meV/\AA{})} & \hd{$F_{\mathrm{core}}$\\(meV/\AA{})} & {$n_\mathrm{s}$} & \hd{Shift\\($\kT$)} \\
\midrule
Reference (one water, no contact) & 9 & 0.80 & 26.5 & 46.1 & \na & \na \\
Water-starved, no contact         &  7 & 0.95 & 26.2 & 30.8 & 6 & +0.11 \pm 0.97 \\
Water-starved, chloride contact   & 14 & 0.77 & 26.0 & 42.2 & 4 & +1.91 \pm 1.18 \\
Chloride contact with one water   &  4 & 0.76 & 26.7 & 37.4 & 4 & +1.42 \pm 0.63 \\
\midrule
All structures                    & 34 & 0.82 & 26.3 & 40.7 & \na & \na \\
\bottomrule
\end{tabular}
\end{table}

The all-atom force RMSE (26.3~meV/\AA{}) is 0.89 times the test-set value, so the water-starved environments are not harder for the model than typical configurations. The reference-state proton-core RMSE is raised by a single structure (102~meV/\AA{}). None of the shifts differs significantly from zero; positive values would make the water-starved states slightly less favorable in the model than in DFT, which would reduce rather than create trapping. Energies cannot be compared across different trajectories because cell-specific energy offsets (about 0.5~meV/atom, roughly $3\,\kT$ for these cells) exceed the state differences.

\subsection{Numerical precision}

All molecular dynamics used the model in float32 arithmetic. The same model was evaluated in float32 and float64 on the 158 held-out test structures and the 118 on-policy structures (Table~\ref{tab:si-precision}). Forces agree to 0.008~meV/\AA{} RMS (maximum component difference 0.07~meV/\AA{}), more than three orders of magnitude below the force RMSE. No float64 MD comparison was performed, but the single-point force comparison indicates that precision effects on the sampled configurations are small. Total energies differ by 0.04--0.21~meV/atom. The difference depends on the cell composition but is nearly constant within one trajectory: its within-trajectory standard deviation is $0.02\,\kT$ (median over 17 trajectories), and the change of any same-trajectory energy difference is at most $0.22\,\kT$ (95th percentile $0.15\,\kT$), well below the uncertainties of the state shifts. Energy RMSEs against DFT change by less than 0.08~meV/atom between the two precisions, and force RMSEs are unchanged.

\begin{table}[!htp]
\centering
\tablesize
\caption{float32 versus float64 evaluation of the v3 model. $\Delta$ denotes float32 minus float64. RMSEs are against DFT, evaluated in float32 (f32) and float64 (f64).}
\label{tab:si-precision}
\begin{tabular}{@{}l
                S[table-format=3.0]
                S[table-format=1.2]
                S[table-format=1.3]
                S[table-format=1.2]
                S[table-format=1.2]
                S[table-format=1.2]
                S[table-format=2.2]
                S[table-format=2.2]@{}}
\toprule
 & & & & & \grp{2}{\stackc{$E$ RMSE\\(meV/atom)}} & \grp{2}{\stackc{$F$ RMSE\\(meV/\AA{})}} \\
\cmidrule(lr){6-7}\cmidrule(l){8-9}
Set & {$n$} & \hd{max $|\Delta E|$\\(meV/atom)} & \hd{$\Delta F$ RMS\\(meV/\AA{})} & \hd{max $|\Delta F|$\\(meV/\AA{})} & {f32} & {f64} & {f32} & {f64} \\
\midrule
Test              & 158 & 0.21 & 0.008 & 0.06 & 0.88 & 0.93 & 29.59 & 29.59 \\
On-policy set 1   &  40 & 0.21 & 0.008 & 0.07 & 0.93 & 0.89 & 25.18 & 25.18 \\
On-policy set 2   &  44 & 0.21 & 0.008 & 0.05 & 0.96 & 0.89 & 26.47 & 26.47 \\
Water-starved set &  34 & 0.07 & 0.007 & 0.05 & 0.84 & 0.78 & 26.26 & 26.26 \\
\bottomrule
\end{tabular}
\end{table}

\section{Frozen-environment water-to-ethanol scans}

Each transfer scan moves only the transferring H along the water-oxygen to ethanol-oxygen axis in a frozen solvent configuration, from O$_\mathrm{w}$--H $=0.90$~\AA{} to O$_\mathrm{e}$--H $=0.90$~\AA{} in 11 points. Three transfer events at $\xe=0.2129$, 0.4479, and 0.7301, taken from one-proton cells 1, 3, and 1 in the NVE window (hops at 45.04, 44.92, and 42.08~ps), were each sampled at three configurations before transfer, labelled long, mid, and short in the sampling protocol, for 99 DFT points. The $\xe=0.7301$ event comes from cell 1 of Table~\ref{tab:si-x073}, a trapped cell that shuttles between one water and ethanol. Energies are referenced to the minimum of each scan. The scan profiles test the potential energy surface along selected geometries; because the solvent is frozen, they do not yield a free-energy barrier.

\begin{table}[!htp]
\centering
\tablesize
\caption{DFT--MACE energy-profile errors for the nine transfer scans. The ethanol-side energy is measured from the minimum of that scan.}
\label{tab:si-scans}
\begin{tabular}{@{}l l
                S[table-format=1.2]
                S[table-format=1.2]
                S[table-format=2.1]
                S[table-format=4.0]
                S[table-format=4.0]@{}}
\toprule
 & & & & & \grp{2}{\stackc{Ethanol-side\\energy (meV)}} \\
\cmidrule(l){6-7}
$\xe$ & Stage & \hd{Time before\\hop (ps)} & \hd{O--O\\(\AA{})} & \hd{Profile\\RMSE (meV)} & {DFT} & {MACE} \\
\midrule
0.2129 & Long  & 0.98 & 2.62 & 22.0 &  564 &  592 \\
       & Mid   & 0.54 & 2.49 & 19.7 &  533 &  516 \\
       & Short & 0.02 & 2.34 & 13.3 &  315 &  326 \\
\addlinespace
0.4479 & Long  & 1.08 & 2.63 & 29.4 & 1186 & 1227 \\
       & Mid   & 0.06 & 2.48 & 12.2 &  154 &  146 \\
       & Short & 0.30 & 2.40 & 10.8 &  287 &  270 \\
\addlinespace
0.7301 & Long  & 1.44 & 2.62 & 11.6 &  637 &  631 \\
       & Mid   & 0.26 & 2.48 & 26.3 &  345 &  318 \\
       & Short & 0.02 & 2.38 &  6.6 &  241 &  230 \\
\bottomrule
\end{tabular}
\end{table}

The stage labels follow the sampling protocol and are not chronological for the $\xe=0.4479$ event, where the configuration labelled mid is closer in time to transfer (0.06~ps) than the one labelled short (0.30~ps). Ordered by time before transfer, the ethanol-side energy decreases in all three events, whereas the O--O distance does not decrease monotonically (2.63, 2.40, and 2.48~\AA{} at $\xe=0.4479$). Across all 99 points, the profile RMSE is 18.4~meV, decreasing to 7.0~meV ($0.27\,\kT$) within 0.3~eV of each minimum. DFT and MACE locate the same minimum in eight of nine scans. At high energies, MACE deviations are 0--6\% of the DFT energy. The force RMSE on the moving proton along the scan axis is 116~meV/\AA{}, the proton-site (local-core) force RMSE is 63~meV/\AA{}, and the whole-frame force RMSE is 28~meV/\AA{}.

\begin{figure}[!htp]
\centering
\taggedpanel[0.32]{a}{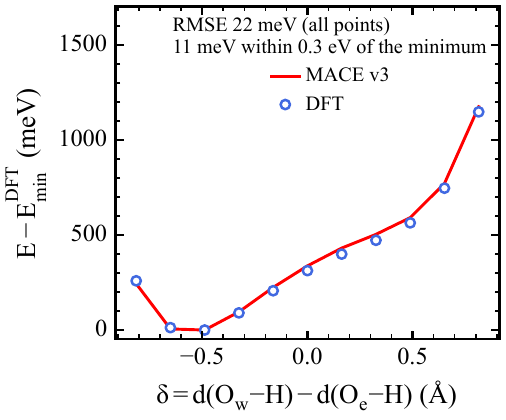}\hfill
\taggedpanel[0.32]{b}{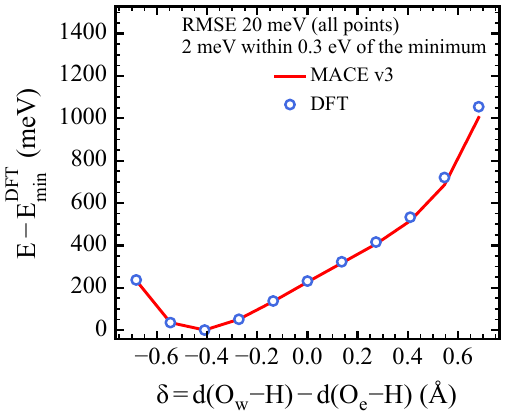}\hfill
\taggedpanel[0.32]{c}{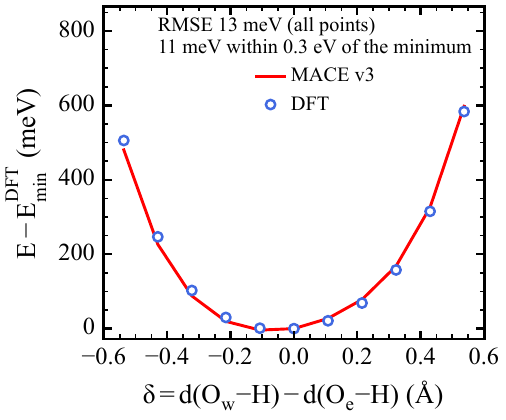}\rowgap
\taggedpanel[0.32]{d}{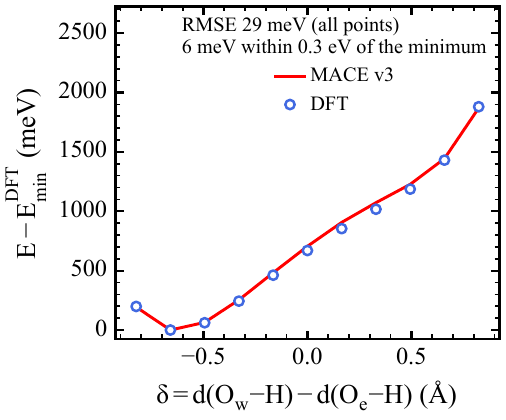}\hfill
\taggedpanel[0.32]{e}{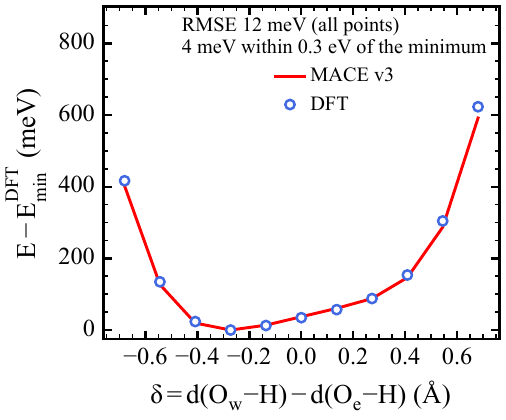}\hfill
\taggedpanel[0.32]{f}{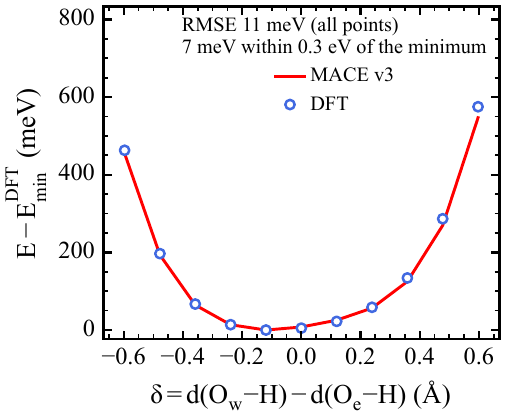}\rowgap
\taggedpanel[0.32]{g}{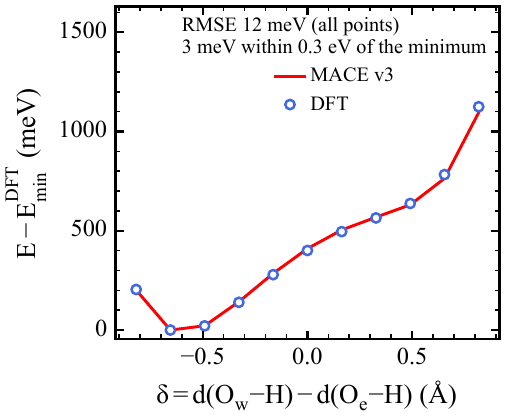}\hfill
\taggedpanel[0.32]{h}{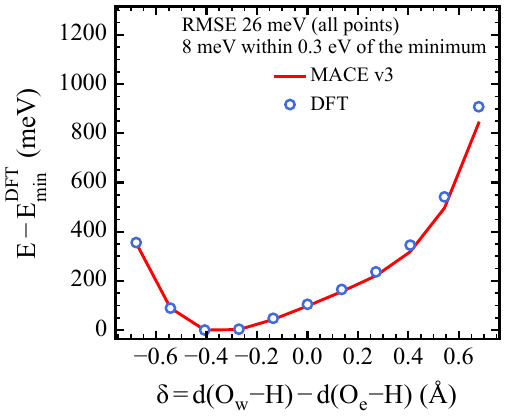}\hfill
\taggedpanel[0.32]{i}{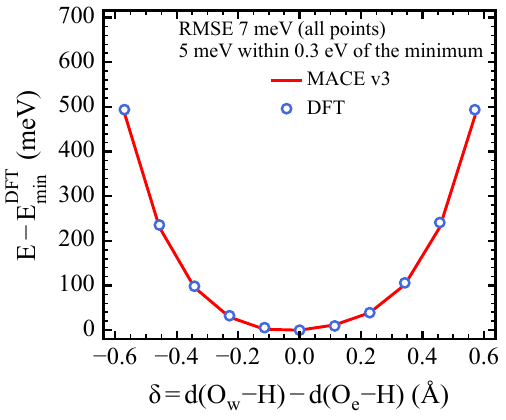}
\caption{All nine DFT--MACE water-to-ethanol energy profiles: (a)--(c) $\xe=0.2129$, (d)--(f) 0.4479, and (g)--(i) 0.7301; within each row, the configurations labelled long, mid, and short (times before transfer in Table~\ref{tab:si-scans}; for $\xe=0.4479$ the mid configuration is the latest). No free-energy barrier is inferred from these frozen-environment scans.}
\label{fig:si-scans}
\end{figure}

\begin{figure}[!htp]
\centering
\taggedpanel[0.32]{a}{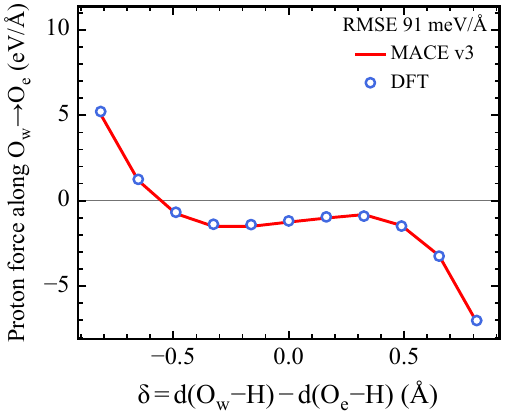}\hfill
\taggedpanel[0.32]{b}{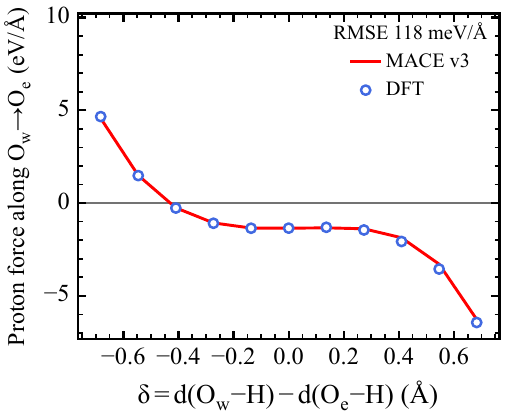}\hfill
\taggedpanel[0.32]{c}{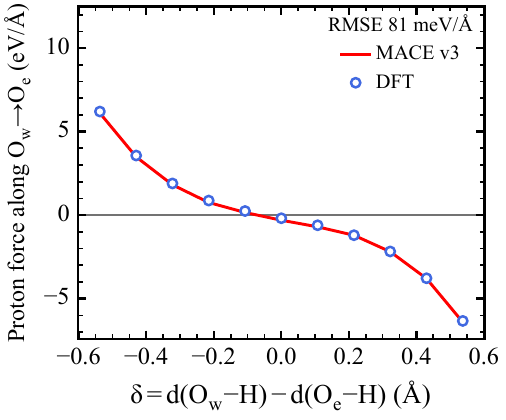}\rowgap
\taggedpanel[0.32]{d}{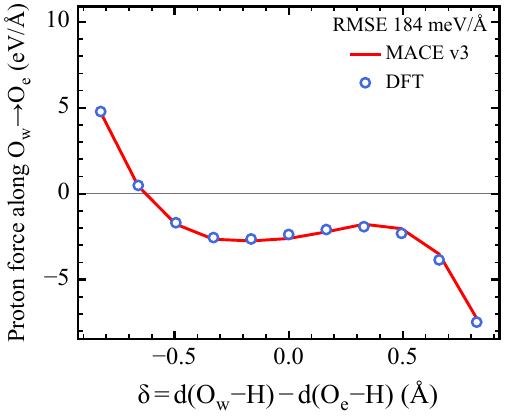}\hfill
\taggedpanel[0.32]{e}{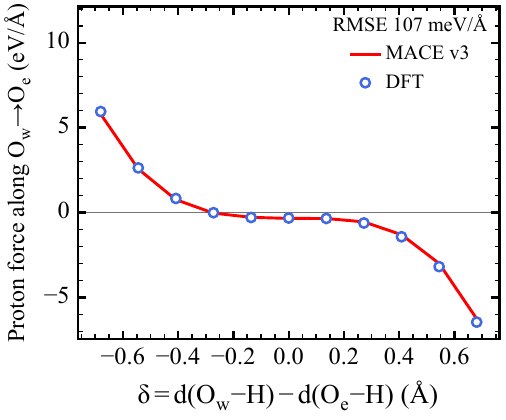}\hfill
\taggedpanel[0.32]{f}{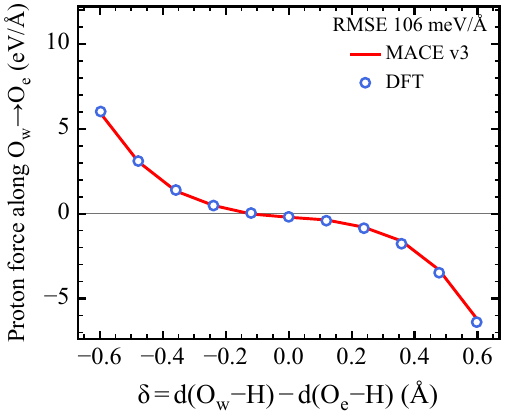}\rowgap
\taggedpanel[0.32]{g}{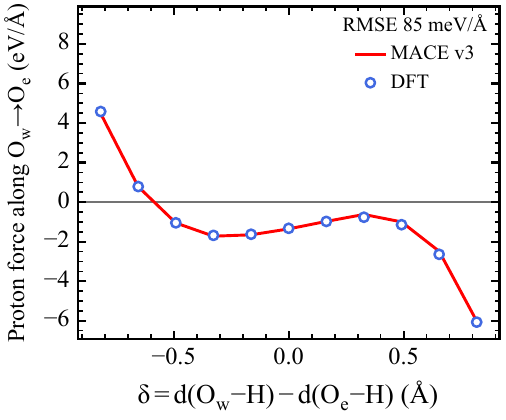}\hfill
\taggedpanel[0.32]{h}{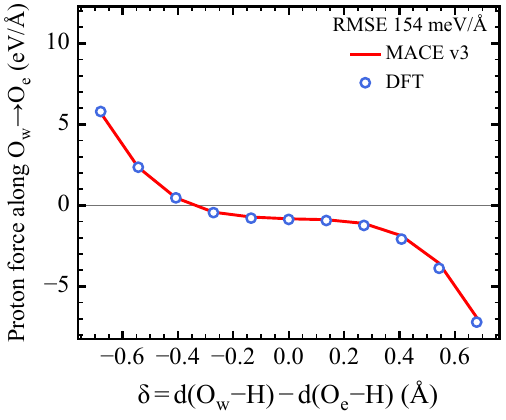}\hfill
\taggedpanel[0.32]{i}{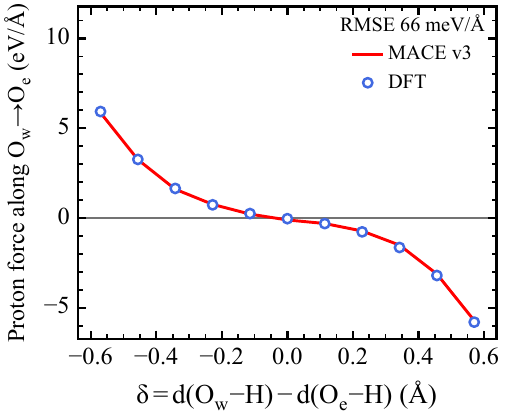}
\caption{DFT and MACE force profiles for the moving proton along the transfer coordinate for the nine scans in Fig.~\ref{fig:si-scans}, in the same panel order: (a)--(c) $\xe=0.2129$, (d)--(f) 0.4479, (g)--(i) 0.7301, each as long, mid, short. The compressed geometries have larger proton-core force errors than typical production frames.}
\label{fig:si-scan-forces}
\end{figure}

\section{Structure and additional RDFs}

RDF peak heights in ethanol-rich cells are affected by normalization to the decreasing water number density. Coordination numbers, evaluated with the stated first-shell cutoff, provide the more direct measure of neighbor loss and are reported in the main text.

\begin{figure}[!htp]
\centering
\taggedpanel[0.32]{a}{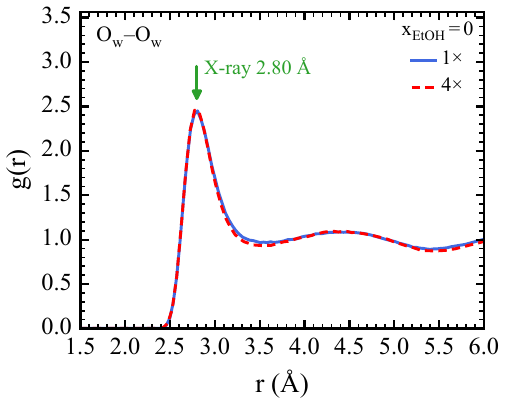}\hfill
\taggedpanel[0.32]{b}{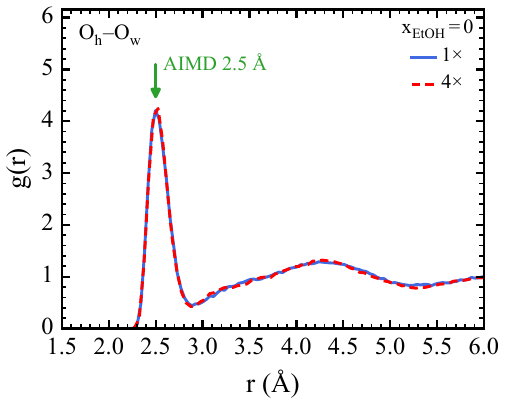}\hfill
\taggedpanel[0.32]{c}{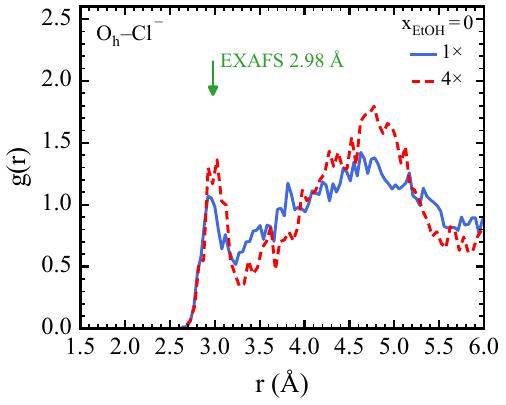}
\caption{Pure-water reference radial distribution functions for (a) water--water, (b) hydronium--water, and (c) hydronium--chloride oxygen pairs. Solid curves show the eight one-proton cells pooled; dashed curves show the four-proton cell. Reference peak positions are marked: (a) X-ray, Skinner \emph{et al.}, J.\ Chem.\ Phys.\ \textbf{138}, 074506 (2013); (b) ab initio MD, Tuckerman \emph{et al.}, J.\ Chem.\ Phys.\ \textbf{103}, 150 (1995); (c) EXAFS contact pair, Fulton and Balasubramanian, J.\ Am.\ Chem.\ Soc.\ \textbf{132}, 12597 (2010).}
\label{fig:si-rdfs-pure-water}
\end{figure}

\begin{figure}[!htp]
\centering
\taggedpanel[0.32]{a}{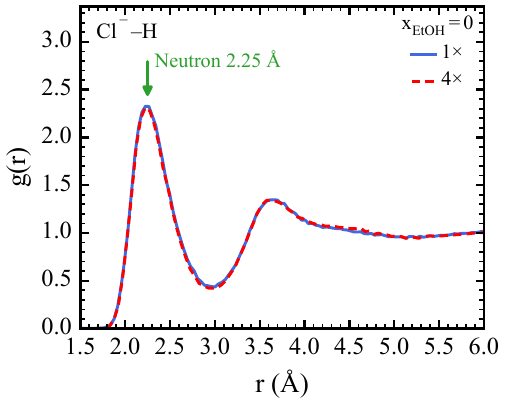}\hfill
\taggedpanel[0.32]{b}{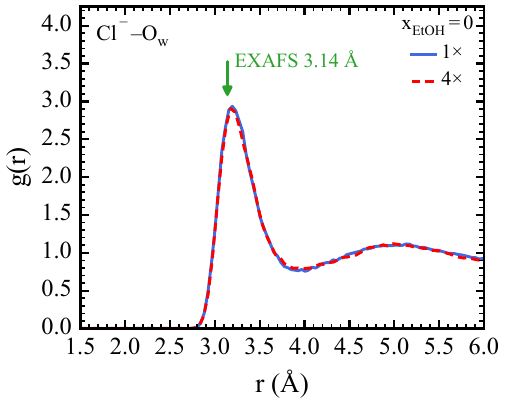}\hfill
\taggedpanel[0.32]{c}{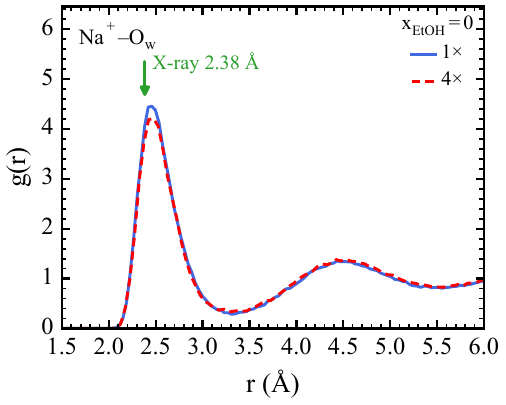}
\caption{Pure-water reference radial distribution functions for (a) chloride--hydrogen, (b) chloride--water oxygen, and (c) sodium--water oxygen pairs. Solid curves show the eight one-proton cells pooled; dashed curves show the four-proton cell. Experimental peak positions are marked: (a) neutron diffraction, Powell \emph{et al.}, Faraday Discuss.\ Chem.\ Soc.\ \textbf{85}, 137 (1988); (b) EXAFS, Fulton and Balasubramanian, J.\ Am.\ Chem.\ Soc.\ \textbf{132}, 12597 (2010); (c) X-ray, Galib \emph{et al.}, J.\ Chem.\ Phys.\ \textbf{146}, 084504 (2017).}
\label{fig:si-rdfs-pure-water-ions}
\end{figure}

\begin{figure}[!htp]
\centering
\taggedpanel[0.32]{a}{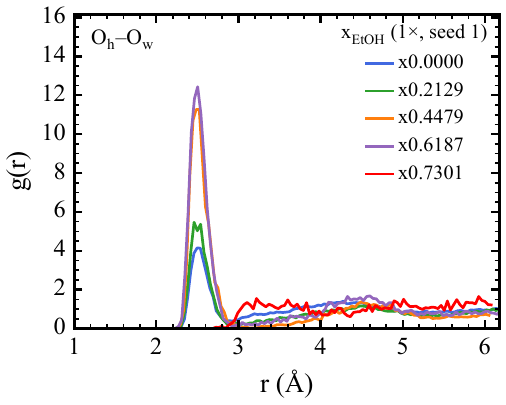}\hfill
\taggedpanel[0.32]{b}{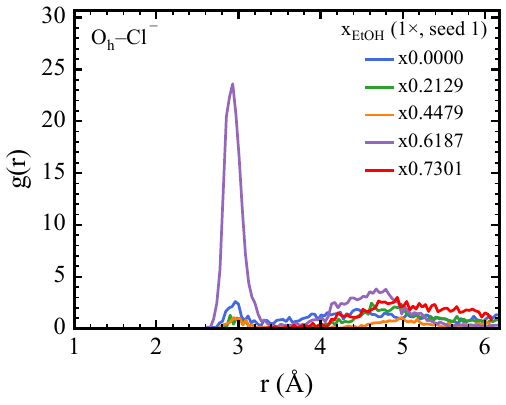}\hfill
\taggedpanel[0.32]{c}{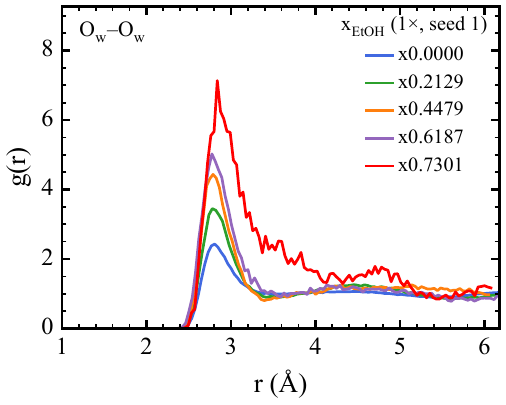}
\caption{One-proton RDFs for (a) hydronium--water, (b) hydronium--chloride, and (c) water--water pairs across all five production compositions (first one-proton cell at each composition).}
\label{fig:si-rdfs-solvation}
\end{figure}

\begin{figure}[!htp]
\centering
\taggedpanel[0.32]{a}{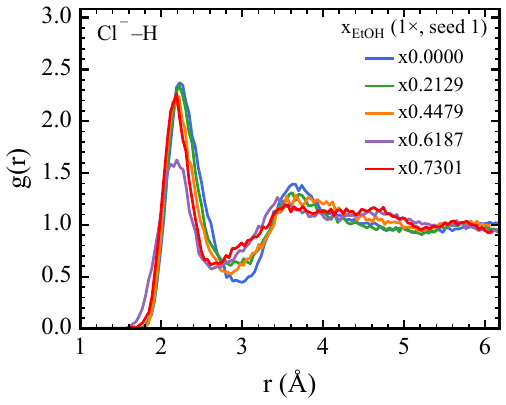}\hfill
\taggedpanel[0.32]{b}{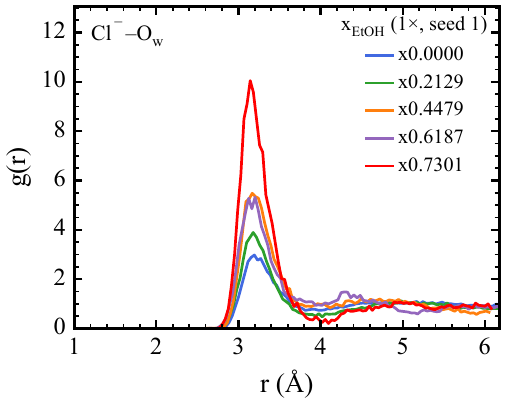}\hfill
\taggedpanel[0.32]{c}{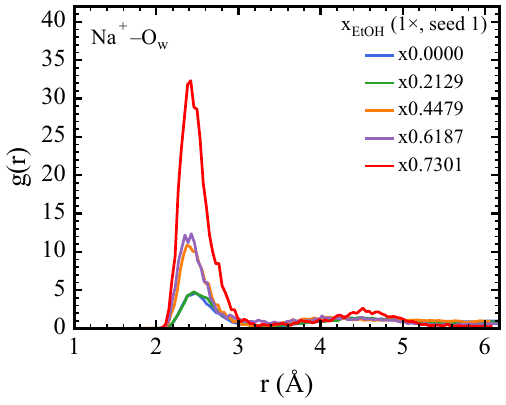}
\caption{One-proton RDFs for (a) chloride--hydrogen, (b) chloride--water, and (c) sodium--water pairs across all five production compositions (first one-proton cell at each composition). Changes in peak height should be interpreted with the composition-dependent water density in mind.}
\label{fig:si-rdfs-ions}
\end{figure}

\section{Dynamics, statistical uncertainty, and controls}

\begin{figure}[!htp]
\centering
\taggedpanel[0.48]{a}{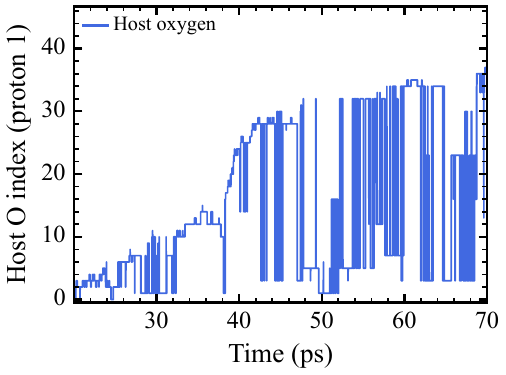}\hfill
\taggedpanel[0.48]{b}{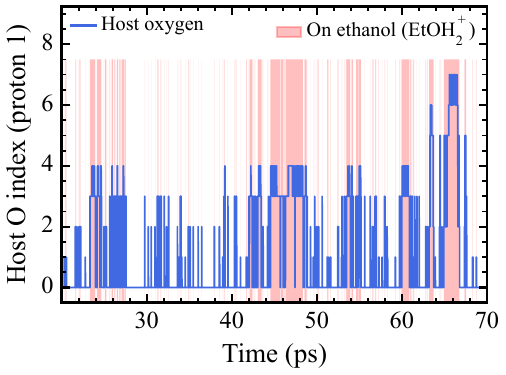}
\caption{Representative proton-coordinate traces: (a) a water-to-water transfer event in pure water ($\xe=0$) and (b) a water-to-ethanol transfer event at $\xe=0.7301$.}
\label{fig:si-representative-hops}
\end{figure}

Representative proton-coordinate traces for a water-to-water transfer in pure water and a water-to-ethanol transfer at $\xe=0.7301$ are shown in Fig.~\ref{fig:si-representative-hops}.

Table~\ref{tab:si-production} collects the composition-level production observables. One-proton entries are means and SEMs over independent cells ($n=8$ at every composition). Four-proton entries are single-run values per proton and carry no between-cell uncertainty. At $\xe=0.7301$, the wide one-proton SEM reflects a bimodal distribution of trajectories (Table~\ref{tab:si-x073}), not measurement noise within independent frames.

\begin{table}[!htp]
\centering
\tablesize
\setlength{\tabcolsep}{3.6pt}
\caption{Production observables over 20--70~ps. One-proton (1p) values are mean $\pm$ SEM over $n=8$ independent cells at each composition; four-proton (4p) cells are one run each with four tracked protons. Hop rates are per proton in ps$^{-1}$; ethanol-host, chloride-contact, and Zundel columns are trajectory fractions.}
\label{tab:si-production}
\begin{tabular}{@{}l
                S[table-format=1.2(2)]
                S[table-format=1.2]
                S[table-format=1.2(2)]
                S[table-format=1.3(2)]
                S[table-format=1.3]
                S[table-format=1.2(2)]
                S[table-format=1.2]
                S[table-format=1.3(2)]@{}}
\toprule
 & \grp{2}{Water hops} & \grp{1}{All hops} & \grp{2}{EtOH host} & \grp{2}{Cl$^-$ contact} & \grp{1}{Zundel} \\
\cmidrule(lr){2-3}\cmidrule(lr){4-4}\cmidrule(lr){5-6}\cmidrule(lr){7-8}\cmidrule(l){9-9}
$\xe$ & {1p} & {4p} & {1p} & {1p} & {4p} & {1p} & {4p} & {1p} \\
\midrule
0.0000 & 1.64 \pm 0.05 & 1.45 & 1.64 \pm 0.05 & {0}           & {0}   & 0.05 \pm 0.01 & 0.05 & 0.137 \pm 0.003 \\
0.2129 & 1.28 \pm 0.07 & 1.16 & 1.41 \pm 0.07 & 0.051 \pm 0.013 & 0.039 & 0.18 \pm 0.05 & 0.09 & 0.127 \pm 0.003 \\
0.4479 & 1.21 \pm 0.08 & 1.20 & 1.36 \pm 0.10 & 0.053 \pm 0.012 & 0.067 & 0.19 \pm 0.06 & 0.20 & 0.135 \pm 0.004 \\
0.6187 & 0.98 \pm 0.08 & 1.08 & 1.13 \pm 0.08 & 0.061 \pm 0.017 & 0.041 & 0.27 \pm 0.09 & 0.35 & 0.116 \pm 0.005 \\
0.7301 & 0.59 \pm 0.22 & 0.54 & 1.01 \pm 0.18 & 0.117 \pm 0.046 & 0.108 & 0.62 \pm 0.12 & 0.44 & 0.097 \pm 0.014 \\
\bottomrule
\end{tabular}
\end{table}

The water-to-water hop rate at $\xe=0.7301$ is particularly sensitive to whether the single excess proton keeps a water neighbor during a finite trajectory. Four of the eight one-proton cells make almost no net water-to-water hops, while the other four hop at 1.00--1.34~ps$^{-1}$ (Table~\ref{tab:si-x073}). Three cells remain in chloride contact for more than 90\% of the production window, and the remaining cells spend 8--83\% of the time in contact; these finite-time histories set the broad SEM. The four-proton values are a useful comparison at every composition but are still single runs, not converged thermodynamic estimates; their block SEMs underestimate the uncertainty where contact episodes exceed 10~ps.

The slowdown range quoted in the main text treats the trapped fraction at $\xe=0.7301$ as binomial. Four trapped cells out of eight give a 95\% Clopper--Pearson interval [C.\ J.\ Clopper and E.\ S.\ Pearson, Biometrika \textbf{26}, 404 (1934)] of 0.16--0.84 for the trapped fraction. Combining this interval with the mean rates of the mobile cells (1.17~ps$^{-1}$; cells 2, 5, 7, 8) and the trapped cells (0.02~ps$^{-1}$; cells 1, 3, 4, 6) gives an $\xe=0.7301$ water-to-water rate of about 0.2--1.0~ps$^{-1}$, that is, a 1.7- to 8-fold decrease relative to pure water ($1.64$~ps$^{-1}$). This estimate assumes that the mobile and trapped rates are themselves representative; it is a measure of finite-sample uncertainty, not a confidence interval from a fitted model.

\begin{figure}[!htp]
\centering
\taggedpanel[0.32]{a}{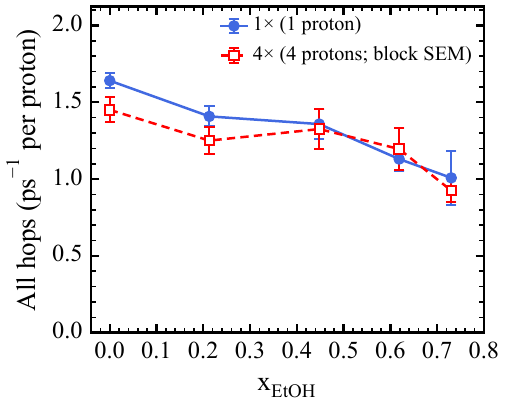}\hfill
\taggedpanel[0.32]{b}{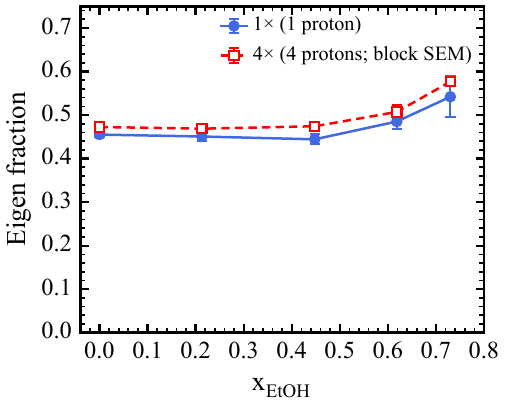}\hfill
\taggedpanel[0.32]{c}{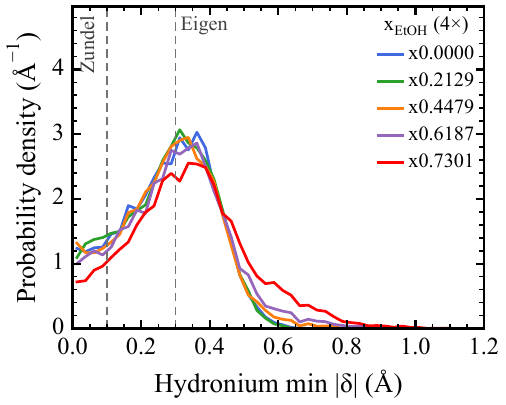}
\caption{Additional dynamics observables: (a) all host changes including ethanol, (b) the Eigen-like fraction, and (c) the $|\delta|$ distribution in the four-proton cells.}
\label{fig:si-more-dynamics}
\end{figure}

\begin{figure}[!htp]
\centering
\taggedpanel[0.45]{a}{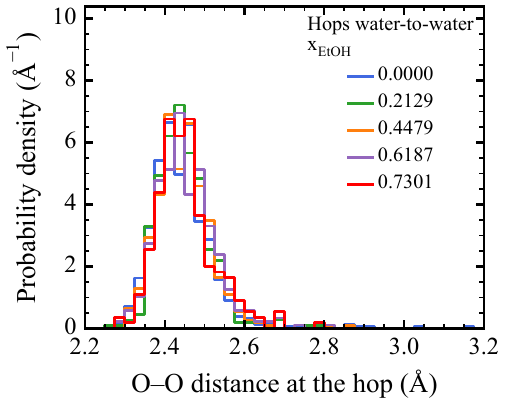}\hspace{0.04\linewidth}%
\taggedpanel[0.45]{b}{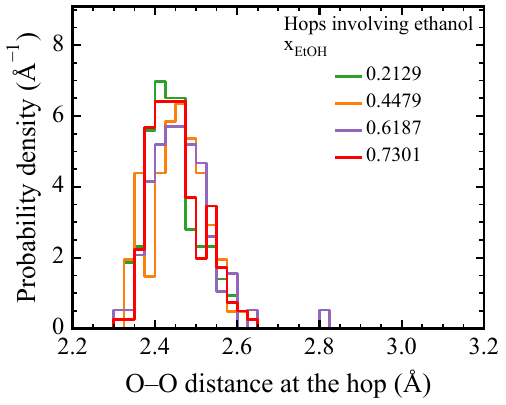}
\caption{Donor--acceptor O--O distance at the hop frame, one-proton cells, 20--70~ps: (a) water-to-water hops and (b) hops with an ethanol donor or acceptor, by composition. Relayed hops with O--O above 3.2~\AA{} are outside the plotted range.}
\label{fig:si-hop-oo}
\end{figure}

The donor--acceptor O--O distance at the frame of each accepted hop (Fig.~\ref{fig:si-hop-oo}) has a median of 2.44--2.45~\AA{} for water-to-water hops at every composition (interquartile range about 2.40--2.50~\AA{}) and 2.44--2.47~\AA{} for hops involving ethanol. These similar hop-conditioned distributions provide a consistency check, not evidence that ethanol leaves the transfer geometry unchanged, because accepted hops are selected for occurring near transfer geometries. In 2.7--7.8\% of accepted water-to-water hops and 6--10\% of ethanol-involving hops, the O--O distance at the hop frame exceeds 2.7~\AA{} (up to about 4~\AA{}), consistent with relay through an intermediate host occupied for less than the 0.1~ps persistence threshold, so that the recorded donor and acceptor are not nearest neighbors; those above 3.2~\AA{} fall outside the plotted range.

\begin{figure}[!htp]
\centering
\taggedpanel[0.40]{a}{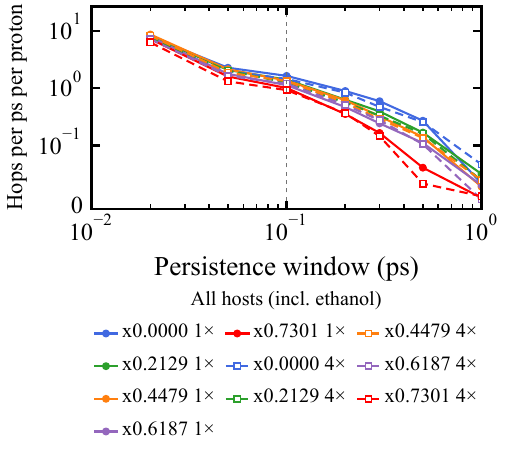}\hspace{0.06\linewidth}%
\taggedpanel[0.40]{b}{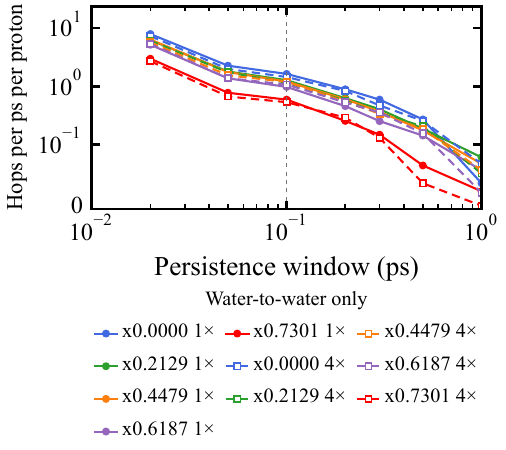}
\caption{Sensitivity of (a) all-host and (b) water-to-water hop rates to the minimum host-persistence threshold. The 0.1~ps threshold used in the main analysis suppresses short-lived recrossings.}
\label{fig:si-persistence}
\end{figure}

The thermostat comparison uses the 20--40~ps Langevin and 40--70~ps NVE windows. For the 24 one-proton cells with $\xe\leq0.45$, the NVE-to-Langevin ratio of summed water-hop rates is 1.13 (68\% bootstrap interval 1.05--1.23), and across all 40 one-proton cells it is 1.16 (1.07--1.26). This suggests Langevin rates may be about 10--20\% lower in the one-proton cells, plausibly reflecting the 2~ps$^{-1}$ friction as well as finite-window sampling; the composition trend is nevertheless the same in both windows (one-proton means 1.62 to 0.54~ps$^{-1}$ in Langevin and 1.66 to 0.63~ps$^{-1}$ in NVE). The five four-proton cells give a ratio of 0.87, with NVE slower than Langevin, but this is one four-proton run per composition. The window comparison therefore does not isolate thermostat effects. NVE temperatures range from 272 to 315~K in one-proton runs and from 288 to 306~K in four-proton runs, with an overall mean of 295~K.

\begin{figure}[!htp]
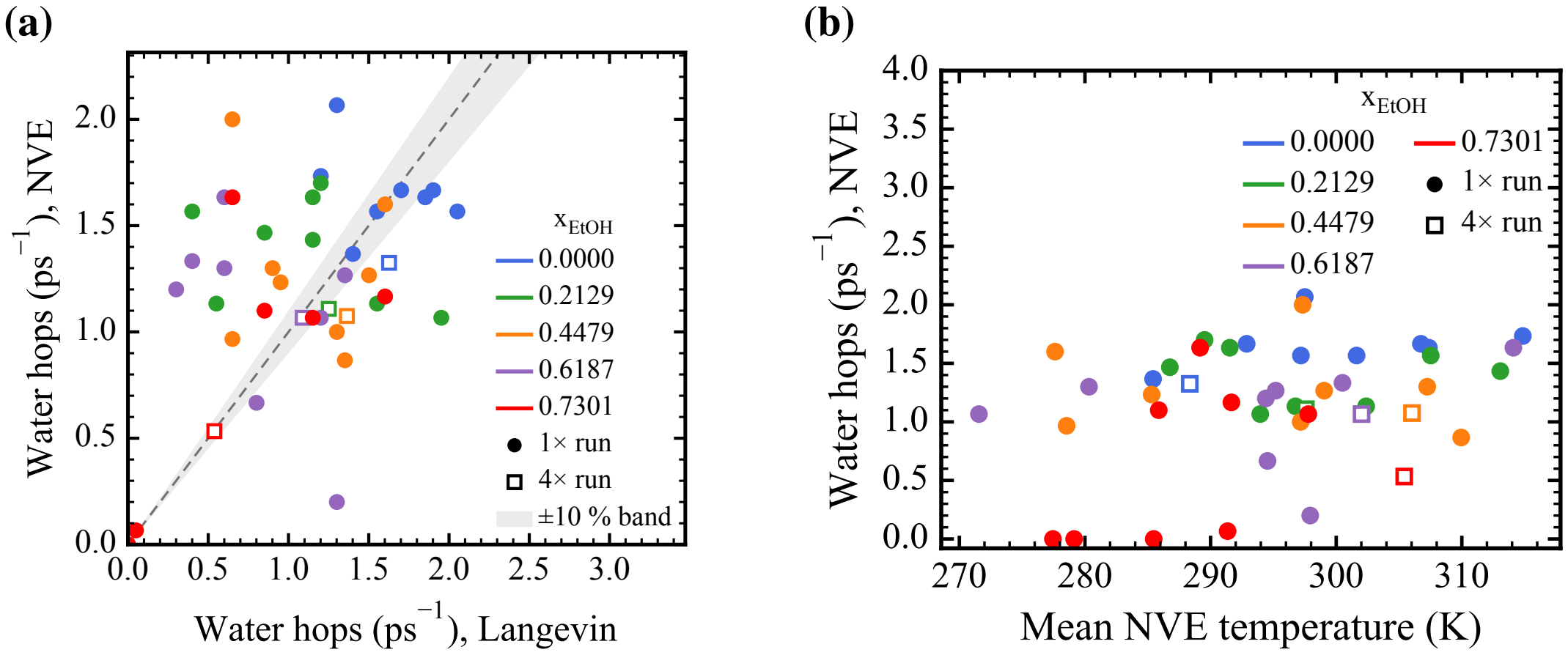

\centering
\taggedpanelh[0.337]{a}{FigS18a_lang_vs_nve.pdf}\hspace{0.06\linewidth}%
\taggedpanelh[0.337]{b}{FigS18b_T_vs_rate.pdf}
\caption{Thermostat and temperature diagnostics. (a) Water-hop rates in the Langevin and NVE windows, per run; (b) NVE rate versus mean NVE temperature. Differences between windows are confounded by changes in pairing state and by finite sampling.}
\label{fig:si-thermostat}
\end{figure}

\begin{figure}[!htp]
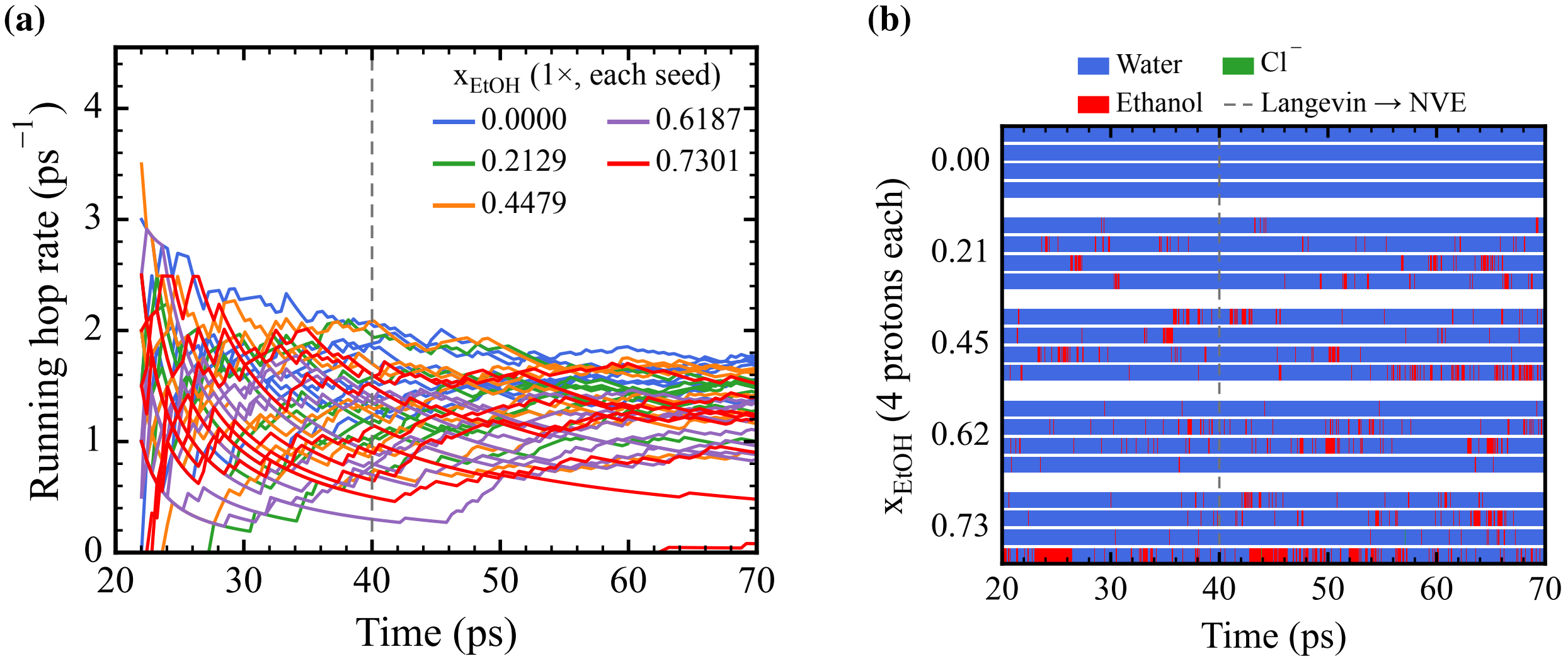

\centering
\taggedpanelh[0.40]{a}{FigS19a_running_rate.pdf}\hfill
\taggedpanelh[0.40]{b}{FigS19b_states_4x.pdf}
\caption{Production convergence and four-proton host states. (a) Running-rate traces, showing why the full 50~ps production interval matters at $\xe\geq0.62$. (b) Proton host versus time for the four protons of the four-proton cell at each composition, grouped by composition (blue, water; red, ethanol; green, proton assigned to Cl$^-$, i.e., HCl-like, which is rare). This panel does not show hydronium--chloride contact; contact fractions of the four-proton cells are given in Table~\ref{tab:si-production}. The dashed line marks the Langevin-to-NVE switch.}
\label{fig:si-convergence}
\end{figure}

\section{Contact-state-resolved rates and first-shell water}

Each water-to-water hop is assigned the host--chloride contact state (host oxygen within 3.3~\AA{} of Cl$^-$) of the host the proton leaves. The state-resolved rate is the number of hops from that state divided by the proton time spent in it. One-proton rates are pooled over the cells at each composition, with uncertainties from bootstrap resampling of cells. Four-proton uncertainties are Poisson estimates from the hop counts and do not account for correlation among protons or hops.

\begin{table}[!htp]
\centering
\tablesize
\caption{Water-to-water hopping rates (ps$^{-1}$ per proton) from free hosts and from hosts in chloride contact, 20--70~ps. $f_c$ is the contact fraction. One-proton uncertainties: bootstrap over cells; four-proton: Poisson.}
\label{tab:si-conditional}
\begin{tabular}{@{}l
                S[table-format=1.2]
                S[table-format=1.2(2)]
                S[table-format=1.2(2)]
                S[table-format=1.2]
                S[table-format=1.2(2)]
                S[table-format=1.2(2)]@{}}
\toprule
 & \grp{3}{One proton (8 cells)} & \grp{3}{Four protons (1 cell)} \\
\cmidrule(lr){2-4}\cmidrule(l){5-7}
$\xe$ & {$f_c$} & {Free} & {Contact} & {$f_c$} & {Free} & {Contact} \\
\midrule
0.0000 & 0.05 & 1.64 \pm 0.05 & 1.75 \pm 0.06 & 0.05 & 1.44 \pm 0.09 & 1.75 \pm 0.44 \\
0.2129 & 0.18 & 1.29 \pm 0.07 & 1.26 \pm 0.10 & 0.09 & 1.12 \pm 0.08 & 1.55 \pm 0.29 \\
0.4479 & 0.19 & 1.24 \pm 0.06 & 1.08 \pm 0.27 & 0.20 & 1.15 \pm 0.08 & 1.40 \pm 0.19 \\
0.6187 & 0.27 & 1.01 \pm 0.10 & 0.89 \pm 0.20 & 0.35 & 0.96 \pm 0.09 & 1.28 \pm 0.14 \\
0.7301 & 0.62 & 0.84 \pm 0.33 & 0.44 \pm 0.21 & 0.44 & 0.68 \pm 0.08 & 0.35 \pm 0.06 \\
\bottomrule
\end{tabular}
\end{table}

\begin{figure}[!htp]
\centering
\taggedpanel[0.32]{a}{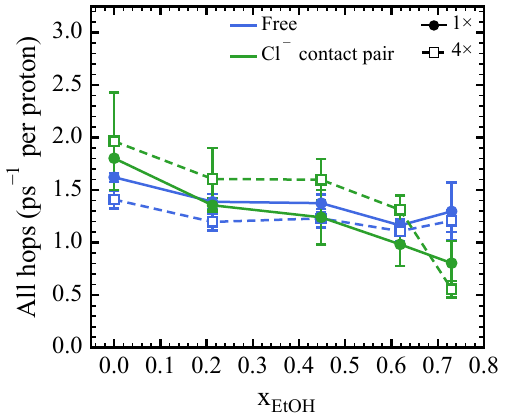}\hfill
\taggedpanel[0.32]{b}{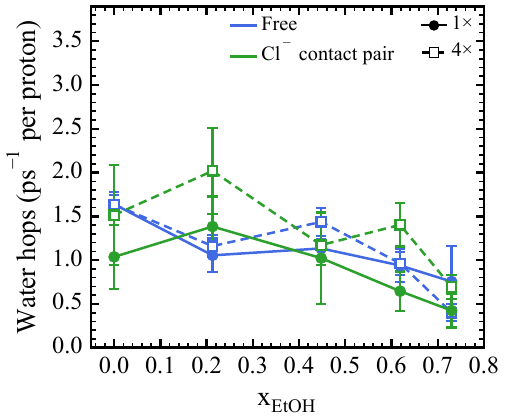}\hfill
\taggedpanel[0.32]{c}{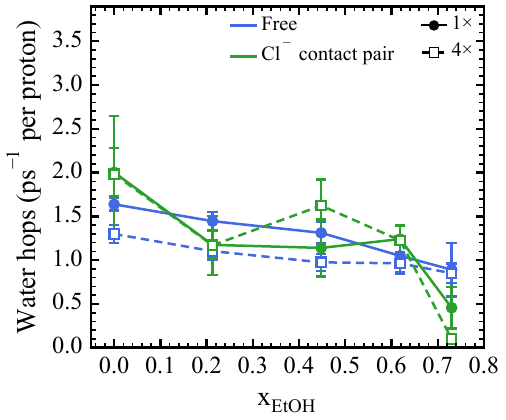}\rowgap
\taggedpanel[0.32]{d}{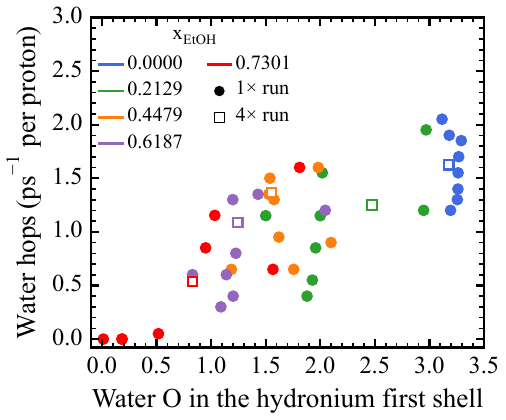}\hspace{0.04\linewidth}%
\taggedpanel[0.32]{e}{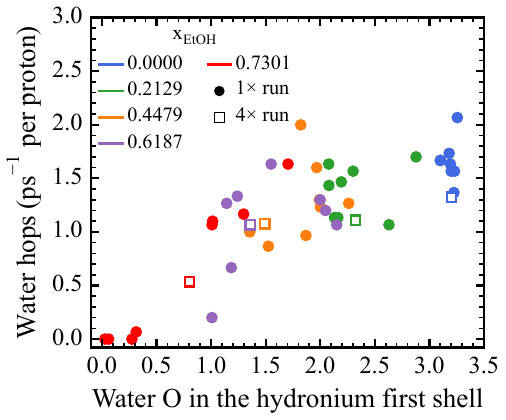}
\caption{Contact-state-resolved rates and first-shell water. (a) All host changes from free and contact hosts (20--70~ps); water-to-water rates from free and contact hosts in (b) the Langevin (20--40~ps) and (c) the NVE (40--70~ps) window; per-trajectory water-to-water rate versus mean first-shell water in (d) the Langevin and (e) the NVE window. Contact rates in a single 20-ps window rest on few picoseconds of contact time per cell and are correspondingly noisy.}
\label{fig:si-conditional}
\end{figure}

Up to $\xe=0.6187$, contact and free rates are similar within uncertainty in the one-proton cells; at 0.7301 the one-proton contact rate is numerically lower than the free rate ($0.44\pm0.21$ versus $0.84\pm0.33$~ps$^{-1}$), but the uncertainties overlap; the four-proton rates are 0.35 and 0.68~ps$^{-1}$ in a single trajectory. The large uncertainty of the one-proton free rate at 0.7301 comes from cells that are rarely in contact yet make almost no water-to-water hops. Table~\ref{tab:si-x073} lists every one-proton cell at that composition. All four slow cells average at most 0.4 first-shell waters; all four mobile cells retain around one or more, including a cell in contact for 95\% of the time. Figure~\ref{fig:si-conditional} shows the state-resolved rates for all host changes and for the separate Langevin and NVE windows, and the per-trajectory relation to first-shell water in each window. This eight-cell, within-composition comparison is more informative than treating the apparent near-zero rate below 0.5 waters as a universal threshold: a water-to-water hop itself requires a water acceptor nearby.

\begin{table}[!htp]
\centering
\tablesize
\caption{The eight one-proton cells at $\xe=0.7301$ (20--70~ps). Hop rates are in ps$^{-1}$; contact and ethanol-host columns are trajectory fractions. First-shell counts are mean numbers of water and ethanol oxygens within 3.0~\AA{} of the hydronium oxygen.}
\label{tab:si-x073}
\begin{tabular}{@{}c
                S[table-format=1.2]
                S[table-format=1.2]
                S[table-format=1.2]
                S[table-format=1.2]
                S[table-format=1.2]
                S[table-format=1.2]
                l@{}}
\toprule
 & \grp{2}{Hop rate} & & & \grp{2}{First shell} & \\
\cmidrule(lr){2-3}\cmidrule(lr){6-7}
Cell & {Water} & {All} & \hd{Cl$^-$\\contact} & \hd{EtOH\\host} & {Water} & {EtOH} & Description \\
\midrule
1 & 0.00 & 0.90 & 0.08 & 0.31 & 0.24 & 2.39 & shuttles between one water and ethanol \\
2 & 1.34 & 1.40 & 0.39 & 0.04 & 1.50 & 1.06 & mobile \\
3 & 0.00 & 0.08 & 0.98 & 0.02 & 0.02 & 1.00 & chloride contact \\
4 & 0.00 & 0.48 & 0.94 & 0.11 & 0.11 & 1.86 & chloride contact \\
5 & 1.10 & 1.22 & 0.95 & 0.04 & 1.02 & 1.00 & mobile despite contact \\
6 & 0.06 & 1.52 & 0.83 & 0.33 & 0.40 & 1.49 & chloride contact, ethanol relay \\
7 & 1.00 & 1.22 & 0.50 & 0.08 & 0.99 & 1.48 & mobile \\
8 & 1.24 & 1.24 & 0.33 & 0.01 & 1.65 & 0.95 & mobile \\
\bottomrule
\end{tabular}
\end{table}

\section{Per-proton analysis of the four-proton cells and onset timing}

\begin{figure}[!htp]
\centering
\taggedpanel[0.32]{a}{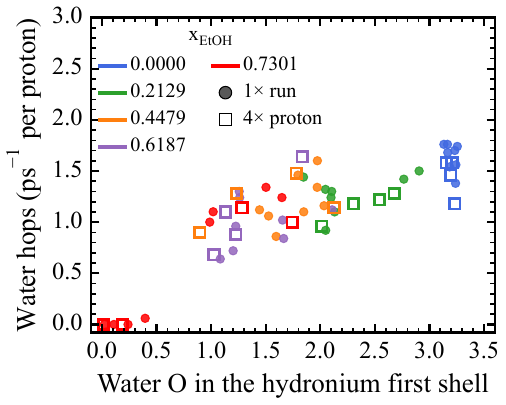}\hfill
\taggedpanel[0.32]{b}{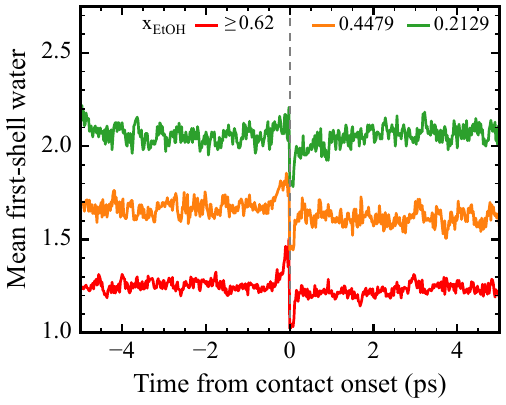}\hfill
\taggedpanel[0.32]{c}{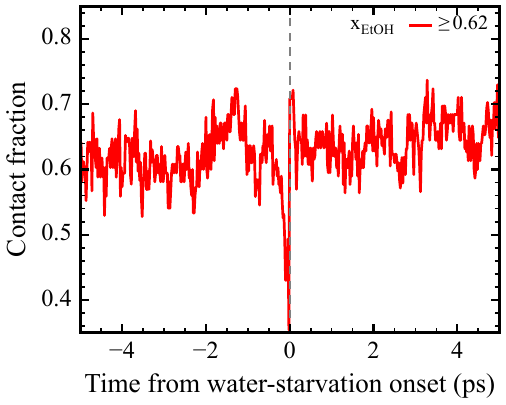}
\caption{Per-proton and onset analyses. (a) Water-to-water hopping rate versus mean first-shell water for each one-proton cell (filled circles) and for each proton of the four-proton cells (open squares); colors, composition. (b) Mean first-shell water around chloride-contact onsets in the one-proton cells, by composition group; onset counts are given in the text. (c) Contact fraction around water-starvation onsets at $\xe\geq0.62$; groups with fewer than ten onsets are omitted. Onsets are defined with the 0.1~ps persistence rule used for hops.}
\label{fig:si-opt}
\end{figure}

Each four-proton cell appears as a single point in the per-trajectory rate--water relation, averaged over its four protons. To test the relation within the larger cells, the accepted host sequence of each four-proton proton was rebuilt from its hops, and its mean first-shell water was computed over the frames in which that host is present (86--98\% of frames). At $\xe=0.7301$, two protons with 0.01 and 0.19 first-shell waters make no water-to-water hops, whereas the other two retain 1.28 and 1.74 waters and hop at 1.14 and 1.00~ps$^{-1}$, respectively. All 16 protons of the four-proton cells at lower ethanol content retain at least 0.90 waters and hop at 0.68--1.64~ps$^{-1}$ [Fig.~\ref{fig:si-opt}(a)]. The trapped/mobile split seen in the one-proton cells therefore recurs within an independent, larger cell.

To ask whether chloride contact precedes or follows water loss, contact and water starvation (no water oxygen within 3.0~\AA{} of the hydronium oxygen) were debounced with the same 0.1~ps persistence rule used for hops, and quantities were averaged around each onset in the one-proton cells. Around 216 contact onsets at $\xe\geq0.62$, the mean first-shell water is 1.25 from 2 to 0.5~ps before onset and 1.21 from 0.5 to 2~ps after [Fig.~\ref{fig:si-opt}(b)]; per composition the values are 2.05/2.04, 1.67/1.62, 1.44/1.42, and 1.11/1.05 at $\xe=0.2129$, 0.4479, 0.6187, and 0.7301 (106, 97, 93, and 123 onsets). A brief excursion within about 0.2~ps of onset reflects the host change that usually accompanies contact formation. Around 79 water-starvation onsets at $\xe\geq0.62$ (76 of them at 0.7301), the contact fraction is 0.65 before and 0.63 after [Fig.~\ref{fig:si-opt}(c)]; at lower ethanol content starvation onsets are too rare to average (two to four per composition). Contact formation therefore does not remove first-shell water on picosecond timescales, and water starvation mostly develops in protons that are already in contact, with no change in pairing at its onset. Neither order is established. Long episodes already under way at the start of a trajectory contribute no onset, so these averages are dominated by shorter episodes.

\section{Stability, energy conservation, and short-range contacts}

The 24 stability checks (eight compositions, three cells per composition, 5~ps per run) are separate from the equilibrated production ensemble. Short HCl-like excursions in these short tests should therefore not be interpreted as equilibrium populations. In production, O--H$\cdots$Cl geometries below 1.4~\AA{} occur in at most 0.24\% of frames in any run.

\begin{figure}[!htp]
\centering
\taggedpanel[0.40]{a}{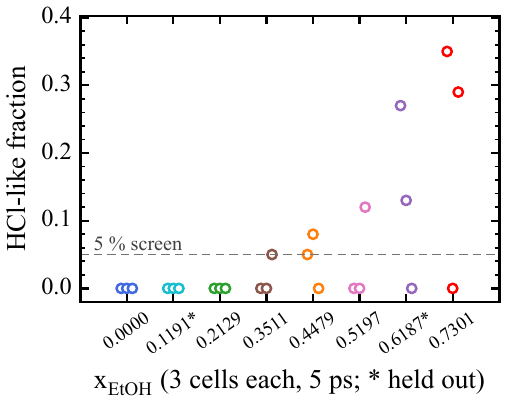}\hspace{0.06\linewidth}%
\taggedpanel[0.40]{b}{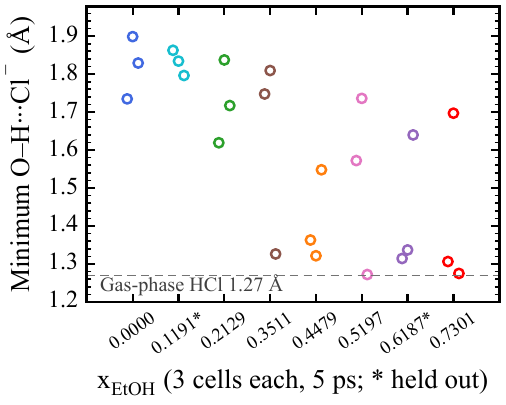}
\caption{Short v3 stability checks: (a) HCl-like frame fraction and (b) minimum O--H$\cdots$Cl distance across the tested compositions and cells. These 5~ps checks are not production-population estimates.}
\label{fig:si-stability}
\end{figure}

NVE energy conservation is assessed using both block means and a linear fit to the full 30~ps segment. Blockwise slopes fluctuate with thermal motion; the whole-run fit is below 0.001~meV\,atom$^{-1}$\,ps$^{-1}$ in each of the 45 production NVE runs (largest 0.00087).

\begin{figure}[!htp]
\centering
\taggedpanel[0.40]{a}{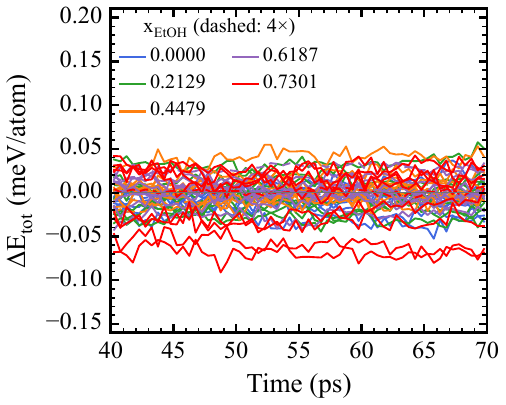}\hspace{0.06\linewidth}%
\taggedpanel[0.40]{b}{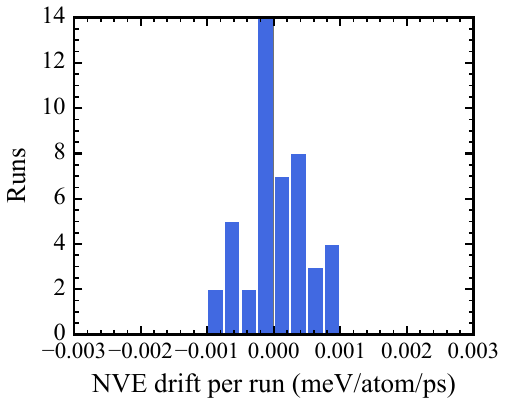}
\caption{NVE energy conservation. (a) Total energy in 0.5~ps block means; (b) whole-run linear drift over 30~ps. Every run is below 0.001~meV\,atom$^{-1}$\,ps$^{-1}$.}
\label{fig:si-nve}
\end{figure}

\begin{figure}[!htp]
\centering
\taggedpanel[0.32]{a}{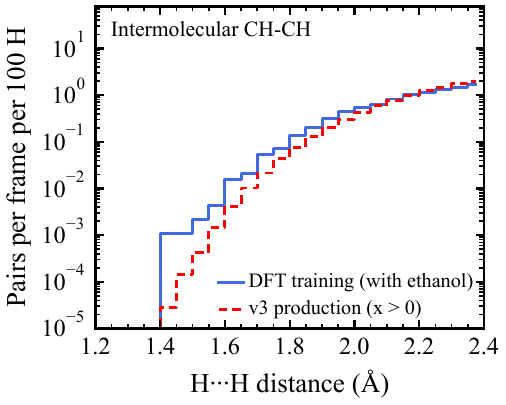}\hfill
\taggedpanel[0.32]{b}{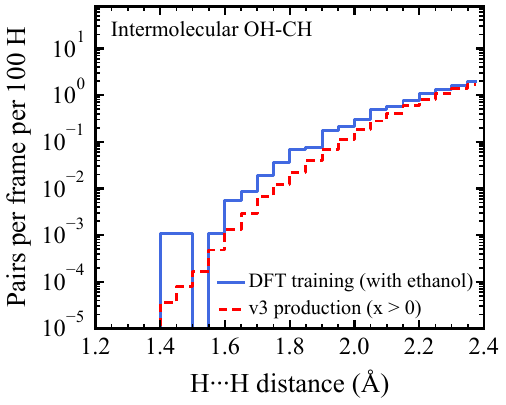}\hfill
\taggedpanel[0.32]{c}{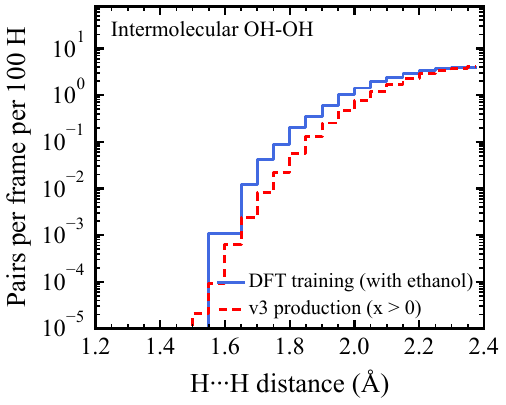}
\caption{Intermolecular H$\cdots$H contact distributions in all 45 v3 production runs and in the DFT training structures for (a) CH--CH, (b) OH--CH, and (c) OH--OH pairs. Training structures contain more short contacts per hydrogen than production at every separation. The shortest production contacts (CH--CH 1.41, OH--CH 1.43, OH--OH 1.44~\AA{}) lie close to the shortest training contacts (1.45, 1.44, 1.56~\AA{}); frames with any contact below 1.6~\AA{} make up at most 1.7\% of a run. Production does not show systematic overcompression.}
\label{fig:si-hh}
\end{figure}